\documentclass[A4paper]{article}

\usepackage[linesnumbered,ruled,vlined]{algorithm2e}
\usepackage{amsmath}
\usepackage{amssymb}
\usepackage{amsthm}
\usepackage{booktabs}
\usepackage{colortbl}
\usepackage{comment}
\usepackage{enumitem}
\usepackage[margin=1in]{geometry}
\usepackage{hyperref}
\usepackage{listings}
\usepackage{multirow}
\usepackage[numbers]{natbib}
\usepackage{siunitx}
\usepackage{subcaption}
\usepackage{tikz}
\usepackage{xcolor}
\usepackage{framed}
\usepackage{wrapfig}

\setlist[itemize]{topsep=0pt, partopsep=0pt, parsep=0pt, itemsep=0pt}
\setlist[enumerate]{topsep=0pt, partopsep=0pt, parsep=0pt, itemsep=0pt}
\setlist[description]{topsep=0pt, partopsep=0pt, parsep=0pt, itemsep=0pt}

\newtheorem{theorem}{Theorem}[section]
\newtheorem{definition}[theorem]{Definition}
\newtheorem{example}[theorem]{Example}
\newtheorem{proposition}[theorem]{Proposition}
\newcommand{\best}[1]{\textbf{\boldmath #1}}
\newcommand{\bestsum}[1]{\underline{#1}}

\begin{document}

\title{Approximate Subgraph Counting Based on Workload-Dependent Summary\footnote{An extended abstract of this technical report has been accepted for publication in Proceedings of the ACM on Management of Data (PACMMOD), Vol.~5, No.~1 (SIGMOD), Article 5, February 2027.}}

\author{
    Yubo Luo, Zhaonian Zou\footnote{Corresponding author.}, and Guangyu Sui\\
    Faculty of Computing, Harbin Institute of Technology, China\\
    \texttt{ybluo@stu.hit.edu.cn; znzou@hit.edu.cn; a1724544030@outlook.com}
}

\date{December 12, 2026}

\maketitle

\begin{abstract}
    Approximate subgraph counting (ASC) is important for the management and mining of graph data. In this paper, a new ASC algorithm called \textsc{WavSC} is proposed. \textsc{WavSC} depends on a workload-dependent summary called WAV. Unlike existing summaries for ASC that are query-independent or single-query-dependent, WAV is built based on both the data graph and a query workload and captures both of their characteristics. The optimal WAV summary is built to maximize its utility with respect to the workload within a storage budget. The experimental evaluation on five real-world datasets shows that WAV summaries can be successfully constructed within the given storage budgets and reasonable construction time, and that \textsc{WavSC} improves the accuracy of estimation over existing query-independent ASC methods, reducing the median error by up to 3.7$\times$ and the tail error by up to 118$\times$, with only a slight increase in online estimation time. For a query that contains some query patterns in the workload, WAV increases the accuracy of estimation; for an unseen query, WAV also supports accurate estimation without building a summary online for the query. Another contribution of this paper is a formal framework of summaries for ASC that encompasses WAV and existing summaries. This study demonstrates that this formal framework can guide the design of new summaries.
\end{abstract}

    
\section{Introduction}
\label{sec:introduction}

The \emph{subgraph counting} (SC) problem~\cite{ASC:DBLP:journals/csur/RibeiroPSAS21} evaluates the number of subgraphs in a data graph $G$ that match a given query graph $Q$, in which subgraph matching is usually defined in terms of graph homomorphism~\cite{G-CARE:DBLP:conf/sigmod/ParkKBKHH20} or subgraph isomorphism~\cite{SubgraphIsomorphism:DBLP:journals/jacm/Ullmann76}. The graph homomorphism problem and the subgraph isomorphism problem are known to be NP-complete~\cite{DISC:DBLP:journals/pvldb/ZhangY0ZC20, SubgraphIsomorphism:DBLP:journals/jacm/Ullmann76}, and the SC problem is proven to be \#P-complete~\cite{DISC:DBLP:journals/pvldb/ZhangY0ZC20, CountingGraphHomomorphism:DBLP:journals/rsa/DyerG00, CountingGraphHomomorphism:DBLP:journals/rsa/DyerG04}. Therefore, it is computationally infeasible to obtain the exact result of SC when $G$ is very large and $Q$ has a complex structure. To deal with the hardness of SC, \emph{approximate subgraph counting} (ASC)~\cite{ASC:DBLP:journals/csur/RibeiroPSAS21} has been extensively studied recently to calculate an accurate estimate of the number of matches of $Q$ in $G$ in a more efficient way than any exact SC method. ASC is also known as cardinality estimation of graph pattern queries~\cite{G-CARE:DBLP:conf/sigmod/ParkKBKHH20} which is important for determining the cost of a query plan~\cite{DBLP:journals/pvldb/LeisGMBK015}. ASC is also essential for network analysis, such as motif discovery in protein interaction networks and social networks~\cite{ASC:DBLP:journals/csur/RibeiroPSAS21} and fraud pattern mining in banking transaction networks~\cite{FindingNeMo:DBLP:conf/vldb/FontesASMAB21}. In all these applications, exact subgraph counting is too costly on large graphs, so ASC is required.

\noindent\underline{\textbf{Related work.}}
Existing ASC methods can be classified into three categories: \emph{sampling-based}, \emph{summary-based}, and \emph{learning-based}. Summary-based methods are the focus of our research. In a summary-based method, a data structure called \emph{summary} or \emph{synopsis} is created in the offline phase to keep the essential information for estimating the number of matches in the online phase. A summary stores the statistics of the matches of small query patterns, such as edges and paths, in the data graph. In online estimation, the estimator decomposes a query into patterns whose statistics are stored in the summary and combines these statistics into an estimate. Therefore, the estimator does not need to access the data graph. Early research on summary-based ASC such as \textsc{Characteristic Set} (\textsc{C-Set})~\cite{C-Set:DBLP:conf/icde/NeumannM11} and \textsc{SumRDF}~\cite{SumRDF:DBLP:conf/www/StefanoniMK18} has been performed for SPARQL queries on RDF graphs over the last decade. The summaries used by \textsc{C-Set} and \textsc{SumRDF} have excessive loss of structural information and depend on restrictive assumptions such as uniformity. Therefore, \textsc{C-Set} only handles star queries, and both have large estimation errors. In recent years, modern summary-based methods have been proposed, such as \textsc{Color}~\cite{COLOR:DBLP:journals/pvldb/DeedsSKS24}, CEG~\cite{CEG:DBLP:journals/pvldb/ChenHWSS22}, and \textsc{PathCE}~\cite{PathCE:DBLP:journals/pvldb/WangYL25}, which have shown higher accuracy than other categories of ASC methods. These modern summaries represent more structural information. First, the vertices in $G$ are partitioned into finer groups according to the distribution of neighbor labels, e.g., in \textsc{Color} and \textsc{PathCE}. Second, in addition to edge patterns, higher-order patterns are utilized, e.g., path patterns in \textsc{PathCE} and subgraph patterns in the Markov table used by CEG.

Summaries are also combined with sampling-based and learning-based ASC. Sampling-based methods suffer from a large sample space that leads to large estimation variance and a high probability of sampling failures. To reduce the sample space for a query, the hybrid methods \textsc{Alley}~\cite{Alley:DBLP:conf/sigmod/KimKFH21} and \textsc{FaSTest}~\cite{FaSTest:DBLP:journals/pvldb/ShinSPH24} use a summary to constrain candidate matches of a query vertex. In the field of learning-based ASC, many end-to-end deep learning (DL) models have been proposed, e.g., LRP~\cite{LRP:DBLP:conf/nips/Chen0VB20}, LSS~\cite{LSS:DBLP:conf/sigmod/ZhaoYZLR21, LSS:DBLP:journals/vldb/ZhaoYLZR23}, \textsc{NeurSC}~\cite{NeurSC:DBLP:conf/sigmod/WangH000022}, and \textsc{LearnSC}~\cite{LearnSC:DBLP:conf/icde/HouZT24}. However, these end-to-end models are difficult to apply in practice because they are usually very large, lack guarantees on estimation error, and are difficult to update~\cite{LearnedCardinalityEstimation:DBLP:journals/pvldb/WangQWWZ21}. To increase accuracy, \textsc{FlowSC}~\cite{FLOWSC:DBLP:journals/pvldb/GuoYZWZL25} designs a graph neural network (GNN) under the guidance of a summary of candidate matches similar to that in \textsc{FaSTest}. \textsc{FactorJoin}~\cite{FactorJoin:DBLP:journals/pacmmod/WuNAKM23} decomposes the ASC problem into a set of subproblems of estimating the number of edges between two specific vertices and trains learning models for estimation. These learning models can be viewed as a new type of summary.

\noindent\underline{\textbf{Motivation.}}
Table~\ref{tab:existing-summaries} presents the features of existing summaries for ASC. They have differences in several aspects.

\begin{table}[t]
    \centering
    \caption{Summaries for ASC.}
    \label{tab:existing-summaries}
    \resizebox{\linewidth}{!}{
        \begin{tabular}{@{}ccccccc@{}}
            \toprule
            ASC method & Summary name & Query dependency & Structural patterns & Pattern match representation & Online estimation \\
            \midrule
            \textsc{C-Set}~\cite{C-Set:DBLP:conf/icde/NeumannM11} & C-Set & Query-independent & Edge patterns & Statistics & Summary-based \\
            \textsc{SumRDF}~\cite{SumRDF:DBLP:conf/www/StefanoniMK18} & Summarization & Query-independent & Edge patterns & Statistics & Summary-based \\
            \textsc{Color}~\cite{COLOR:DBLP:journals/pvldb/DeedsSKS24} & LG & Query-independent & Edge patterns & Statistics & Summary-based \\
            \textsc{PathCE}~\cite{PathCE:DBLP:journals/pvldb/WangYL25} & PSG & Query-independent & Path patterns & Statistics & Summary-based \\
            \textsc{CEG}~\cite{CEG:DBLP:journals/pvldb/ChenHWSS22} & Markov table & Query-independent & Subgraph patterns & Statistics & Summary-based \\
            \textsc{FactorJoin}~\cite{FactorJoin:DBLP:journals/pacmmod/WuNAKM23} & Learning models & Query-independent & Edge patterns & Conditional statistics & Summary-based \\
            \textsc{Alley}~\cite{Alley:DBLP:conf/sigmod/KimKFH21} & TP-index & Query-independent & Subgraph patterns & Candidate vertex matches & Sampling-based \\
            \textsc{FaSTest}~\cite{FaSTest:DBLP:journals/pvldb/ShinSPH24} & CS & Query-dependent & Query edges & Candidate vertex \& edge matches & Sampling-based \\
            \textsc{FlowSC}~\cite{FLOWSC:DBLP:journals/pvldb/GuoYZWZL25} & CS & Query-dependent & Query edges & Candidate vertex \& edge matches & Learning-based \\
            \midrule
            \textsc{WavSC} (this paper) & WAV & Workload-dependent & Edge \& path patterns & Statistics, candidate vertex \& edge matches & Summary-based \\
            \bottomrule
        \end{tabular}
    }
\end{table}

\emph{(1) Query dependency.} A summary is \emph{query-independent} if it is only determined by the data graph; a summary is \emph{query-dependent} if it is determined by both the data graph and the given query. All existing summaries are query-independent except that \textsc{FaSTest} uses a query-dependent summary. A query-independent summary is built offline based on the data graph; however, a query-dependent summary is built online for each query. A query-independent summary is built once and reused for all subsequent queries, so its construction cost is amortized over these queries, and the benefit of the summary increases with the number of queries. In contrast, the construction cost of a query-dependent summary is incurred once for each query.

\emph{(2) Structural patterns.} Different summaries use different types of structural patterns such as edges, paths, acyclic subgraphs, or cyclic subgraphs. In the online estimation phase, it is easy to decompose a query into subqueries in simple patterns (edges or paths) stored in the summary. However, the estimation will strongly depend on the independence assumption, which often results in under-estimation or over-estimation~\cite{COLOR:DBLP:journals/pvldb/DeedsSKS24, PathCE:DBLP:journals/pvldb/WangYL25, ErrorPropagation:DBLP:conf/sigmod/IoannidisC91}. Moreover, one must perform expensive closure probability estimation for cyclic queries. Although complex patterns decrease the dependency on the independence assumption, the number of patterns significantly increases, which increases the difficulty of building the summary and optimally decomposing a query into subqueries in complex patterns stored in the summary~\cite{CEG:DBLP:journals/pvldb/ChenHWSS22}.

\emph{(3) Representation of pattern matches.} In addition to structural patterns, a summary also stores information about the matches of each pattern in the data graph. (1) Existing summary-based methods store in their summaries various statistics about pattern matches~\cite{COLOR:DBLP:journals/pvldb/DeedsSKS24, PathCE:DBLP:journals/pvldb/WangYL25}, so these summaries are \emph{statistics-based}. Estimation based on statistics-based summaries inevitably depends on the independence and uniformity assumption. (2) In \textsc{Alley} and \textsc{FaSTest}, summaries are used to reduce the sample space by constraining candidate matches of each query vertex. Their summaries explicitly store the candidate matches of the query vertices and edges rather than their statistics, so they do not depend on the independence and uniformity assumption. We call these summaries \emph{candidate-based}. Interestingly, the learning-based method \textsc{FlowSC} starts to use candidate-based summaries to guide the design of GNN-based ASC models. Although candidate-based summaries capture more details about candidate matches than using statistics, they require more space than statistics-based summaries. Therefore, we cannot build candidate-based summaries for a lot of queries at the same time. (3) The summary used by \textsc{FactorJoin} consists of learning models that estimate the statistics of pattern matches conditioned on specific data vertices. We call this summary \emph{conditional-statistics-based}. However, model training is costly, and learning models can introduce errors in estimated statistics.

As a consequence, every existing summary has its own distinguished advantages and limitations, and none of them outperforms the others in all aspects. This fact motivates us to design a new summary that combines the advantages of different summaries to achieve better performance. In this paper, we study a novel summary called WAV that has the following features.
\begin{itemize}[leftmargin=1em]
    \item \emph{\underline{W}orkload-aware}. Instead of being query-independent or dependent for a single query, WAV is determined by both the data graph and the query workload. It is aware of both the structure of the data graph and the query patterns.
    \item \emph{\underline{A}ccurate}. WAV uses both statistics and candidate matches to reduce errors. By making an estimation based on candidate matches that do not depend on the independence and uniformity assumption, WAV reduces the negative effect of the independence and uniformity assumption on statistics-based estimation.
    \item \emph{\underline{V}ersatile}. WAV supports ASC not only for queries similar to the workload but also for new unseen queries.
\end{itemize}

\noindent\underline{\textbf{Our method.}}
WAV is designed by solving the following problems.

\emph{(1) Identifying reusable patterns and skewed sources.}
Whole queries are too specific to be widely reused, while individual edges are too local to capture multi-hop correlations. Group-level statistics may also hide large differences among individual vertices. The challenge is to identify reusable path patterns and useful vertex-level match information from the workload and the data graph. Unlike all existing summaries, WAV extracts candidate path patterns from the workload and evaluates the benefit of preserving vertex-level match information according to its deviation from the corresponding group average.

\textit{(2) Configuring summary under fixed storage budget.} Candidate path patterns and vertex-level match information have different storage costs and reduce different forms of approximation error. Storing all candidates may exceed the storage budget, while retaining only edge-level aggregates loses important structural and vertex-level information. The challenge is to define comparable benefits for these heterogeneous candidates and select a summary configuration that maximizes the total benefit under the storage budget. WAV assigns each candidate a workload-weighted local benefit based on the approximation error it can avoid, together with its storage cost. We formulate the summary construction problem as an integer program and solve it to obtain a configuration within the budget.

\textit{(3) Planning online estimation driven by summary.} In online estimation, the statistics stored in WAV are combined to estimate the number of matches of a query. The challenge is to form an estimation plan that optimally uses the statistics to minimize error. To address this challenge, we propose \textsc{WavSC}, an online cardinality estimator based on WAV. Unlike existing summary-based ASC methods that only use the summary rather than planning based on the summary, \textsc{WavSC} constructs a summary-driven estimation plan by decomposing the query into paths whose statistics are available in WAV and ordering them for estimation. The summary-driven plan covers every query edge exactly once, enabling \textsc{WavSC} to estimate the number of matches based on WAV only without accessing the data graph and dropping any cycle-closing query edge.

\noindent\underline{\textbf{Contributions.}}
This paper makes the following contributions.

(1) The first formal framework of summary for ASC is abstracted, which helps us to understand the composition of a summary.

(2) In this abstract framework, the first workload-dependent storage-budgeted summary, called WAV, is designed, and a principled offline construction method is proposed.

(3) An accurate and fast online estimator, called \textsc{WavSC}, is proposed to estimate the cardinality of a query only based on the WAV summary without accessing the data graph.

(4) An extensive experimental evaluation of our approach is performed. \textsc{WavSC} is generally the most accurate summary-based ASC method and outperforms the state-of-the-art summary-and-learning-based ASC method in both accuracy and efficiency on most datasets. Although the summary-and-sampling-based method \textsc{FaSTest}~\cite{FaSTest:DBLP:journals/pvldb/ShinSPH24} is more accurate than \textsc{WavSC}, the unbounded memory usage and the high online cost of summary construction per-query prevent its applications to large data graphs.

\section{Preliminaries}
\label{sec:preliminaries}

A \emph{labeled graph} (graph for short) is a tuple $(V, E, L, l)$, where $V$ is the set of vertices, $E$ is the set of edges, $L$ is the set of labels, and $l: V \to L$ is a function that assigns the label $l(v)$ to a vertex $v \in V$. Subgraph matching can be defined in terms of graph homomorphism or subgraph isomorphism.

\begin{definition}[Graph homomorphism]
    Given two graphs $G = (V, E, L, l)$ and $G' = (V', E', L', l')$, a function $h: V \to V'$ is a \emph{graph homomorphism} from $G$ to $G'$ if (1) $l(v) = l'(h(v))$ for all $v \in V$, and (2) $(h(u), h(v)) \in E'$ for all $(u, v) \in E$.
\end{definition}

\begin{definition}[Graph isomorphism]
    Given two graphs $G = (V, E, L, l)$ and $G' = (V', E', L', l')$, a bijection $g: V \to V'$ is a \emph{graph isomorphism} from $G$ to $G'$ if (1) $l(v) = l'(g(v))$ for all $v \in V$, and (2) $(u, v) \in E$ if and only if $(g(u), g(v)) \in E'$ for all $u, v \in V$.
\end{definition}

\begin{definition}[Subgraph isomorphism]
    Given two graphs $G = (V, E, L, l)$ and $G' = (V', E', L', l')$, an injection $g: V \to V'$ is a \emph{subgraph isomorphism} from $G$ to $G'$ if $g$ is a graph isomorphism from $G$ to a subgraph of $G'$.
\end{definition}

\begin{figure}[t]
    \centering
    \hfill
    \begin{subfigure}[b]{0.4\linewidth}
        \includegraphics[width=\linewidth]{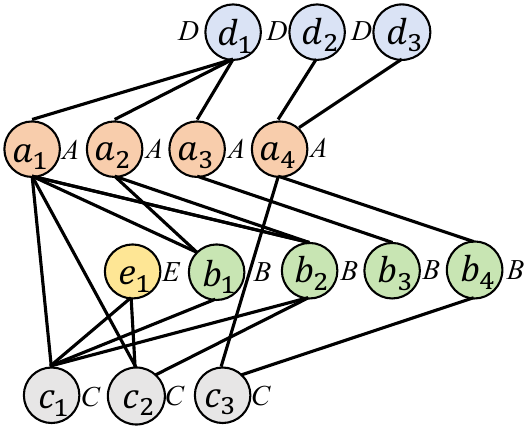}
        \caption{Data graph.}
        \label{fig:data-graph}
    \end{subfigure}
    \hfill
    \begin{subfigure}[b]{0.35\linewidth}
        \includegraphics[width=\linewidth]{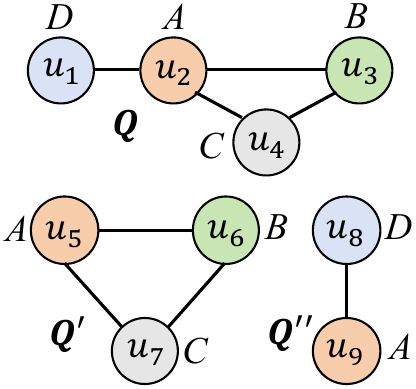}
        \caption{Query graphs.}
        \label{fig:query-graphs}
    \end{subfigure}
    \hfill{}
    \caption{Example of ASC.}
    \label{fig:asc-example}
\end{figure}

Given a data graph $G$ and a query graph $Q$, a graph homomorphism or subgraph isomorphism from $Q$ to $G$ is a \emph{match} of $Q$ in $G$. The \emph{subgraph counting} (SC) problem is to determine the number of matches of $Q$ in $G$, denoted by $\operatorname{card}(Q, G)$. Consider the data graph $G$ and the query graphs $Q$, $Q'$, and $Q''$ in Figure~\ref{fig:asc-example}. We have $\operatorname{card}(Q, G) = 5$, $\operatorname{card}(Q', G) = 4$, and $\operatorname{card}(Q'', G) = 5$.

Since both the graph homomorphism problem and the subgraph isomorphism problem are NP-hard, $\operatorname{card}(Q, G)$ cannot be calculated exactly in polynomial time. Therefore, \emph{approximate subgraph counting} (ASC) has been studied, which returns an estimate $\hat{\operatorname{card}}(Q, G)$ of $\operatorname{card}(Q, G)$. The objective of ASC is to minimize the error between $\operatorname{card}(Q, G)$ and $ \hat{\operatorname{card}}(Q, G)$.\footnote{Summary-based ASC methods, as well as our method in this paper, provide no theoretical guarantee on the approximation ratio, which would be NP-hard to achieve~\cite{ApproxCQ:DBLP:conf/stoc/ArenasCJR21a}.}

For ease of presentation, let $Q = (V_Q, E_Q, L, l_Q)$, where $V_Q = \{u_1, u_2, \dots, u_m\}$, and let $G = (V_G, E_G, L, l_G)$, where $V_G = \{v_1, v_2, \dots, v_n\}$. We also assume that subgraph matching is defined in terms of graph homomorphism. The study in this paper can be adapted to subgraph isomorphism with additional statistics.\footnote{For example, the summary can additionally store the fraction of injective matches of each stored pattern. Assuming that the decomposed query paths of a query $Q$ are independent, the number of subgraph isomorphisms of $Q$ in $G$ is therefore approximated by the number of homomorphisms of $Q$ in $G$ multiplied by the product of the injective-matching fractions of these decomposed paths.}

\section{Formal Framework of Summaries}
\label{sec:formal-framework}

Existing summaries for ASC have both similarities and differences in their designs. Before introducing our summary, we abstract a unified framework of these summaries. This formal framework will help us figure out various summary designs and guide the design of new summaries.

\begin{definition}[Summary]\label{def:formal-summary}
    Given a data graph $G = (V_G, E_G)$ and a query graph $Q = (V_Q, E_Q)$, a summary consists of four components:
    \begin{itemize}[leftmargin=1em]
        \item $\mathcal{V} = \{V_1, V_2, \dots, V_n\} \subseteq 2^{V_G}$: a collection of subsets of $V_G$ used as summary vertices;
        \item $\mathcal{P} = \{P_1, P_2, \dots, P_p\}$: a set of structural patterns. Each pattern $P_i$ has two specified pivot vertices.
        \item $\mathcal{E} \subseteq \mathcal{V} \times \mathcal{V} \times \mathcal{P}$: a relation. For $(V_i, V_j, P_k) \in \mathcal{E}$, let $M(P_k \mid V_i, V_j)$ be the set of matches of $P_k$ in $G$ with one pivot vertex mapped to a vertex in $V_i$ and the other pivot mapped to a vertex in $V_j$.
        \item $\mathcal{M} = \{\tau_1, \tau_2, \dots, \tau_t\}$: a set of mappings. For all $(V_i, V_j, P_k) \in \mathcal{E}$, $\tau_l$ maps $(V_i, V_j, P_k)$ to $M(P_k \mid V_i, V_j)$ or a statistic of $M(P_k \mid V_i, V_j)$.
    \end{itemize}
\end{definition}

The formal summary has a graph representation, where each element $V_i \in \mathcal{V}$ is a summary vertex, each element $(V_i, V_j, P_k) \in \mathcal{E}$ is a summary edge representing the pattern $P_k$ between the summary vertices $V_i$ and $V_j$, and each mapping $\tau_l \in \mathcal{M}$ maps $(V_i, V_j, P_k)$ to a representation of the matches in $M(P_k \mid V_i, V_j)$.

Appendix~\ref{apx:instantiations} presents the instantiations of this framework to the summaries in Table~\ref{tab:existing-summaries}. The four components of the framework induce three design dimensions: the granularity of the vertex groups in $\mathcal{V}$, the order of the patterns in $\mathcal{P}$, and the representation of the pattern matches in $\mathcal{M}$, which ranges from statistics through conditional statistics to matches themselves. Finer vertex groups and a more detailed representation of pattern matches reduce the estimation error caused by the uniformity assumption, and higher-order patterns reduce the error caused by the independence assumption. However, using finer vertex groups, higher-order patterns, and a more detailed representation of pattern matches increases the size of a summary. Therefore, under a fixed storage budget, not all these dimensions can adopt more advantageous options. For example, the lifted graph (LG) summary in \textsc{Color}~\cite{COLOR:DBLP:journals/pvldb/DeedsSKS24} only refines vertex groups but keeps edge patterns and statistics; the path-centric summary graph (PSG) summary in \textsc{PathCE}~\cite{PathCE:DBLP:journals/pvldb/WangYL25} only adopts higher-order patterns; the candidate space (CS) summary in \textsc{FaSTest}~\cite{FaSTest:DBLP:journals/pvldb/ShinSPH24} refines vertex groups and stores matches explicitly, but is query-dependent. The WAV summary in this paper does not uniformly improve the design along all dimensions. Instead, given the storage budget, it combines design options along three dimensions through optimization driven by a query workload (Section~\ref{sec:summary-construction}).

\section{The WAV Summary}
\label{sec:wav-summary}

In the terminology of the proposed formal framework of summaries, our WAV summary is represented as $\mathcal{S}_{\mathrm{WAV}} = (\mathcal{V}_{\mathrm{WAV}}, \mathcal{P}_{\mathrm{WAV}}, \mathcal{E}_{\mathrm{WAV}}, \mathcal{M}_{\mathrm{WAV}})$, which is composed of the following elements.

\noindent\textbf{\underline{$\mathcal{V}_{\mathrm{WAV}}$---Vertex groups.}}
$\mathcal{V}_{\mathrm{WAV}}\subseteq 2^{V_G}$ is a set of disjoint vertex groups obtained by partitioning $V_G$ so that every vertex in $G$ belongs to only one group. Each group serves as the source or target component for the statistics stored in WAV. A vertex group $V_i \in \mathcal{V}_{\mathrm{WAV}}$ may consist of vertices with different labels for a higher compression ratio, so $V_i$ is associated with a set of labels $\Lambda(V_i) = \{l_G(v) \mid v \in V_i\}$. The vertex grouping procedure will be given in Section~\ref{subsec:vertex-grouping}.

\noindent\textbf{\underline{$\mathcal{P}_{\mathrm{WAV}}$---Path patterns.}}
WAV uses path patterns. Each pattern $P \in \mathcal{P}_{\mathrm{WAV}}$ is a labeled directed path pattern in which each pattern vertex has a single label. The pivot vertices of $P$ are certainly its endpoints. Let $\lambda_s(P)$ and $\lambda_t(P)$ denote the labels of the source and target of $P$, respectively. Depending on the length of $P$, $P$ can be classified as either 1-hop path pattern (edge pattern for short) or multi-hop path pattern (path pattern for short). In particular, multi-hop path patterns are selected according to the workload. The two classes of patterns are associated with different forms of statistics to be used by online cardinality estimation.

The rationale behind path patterns is that path patterns strike a balance between expressiveness, maintenance cost, and reusability. Edge patterns lack expressiveness because they are too local to capture distant correlations that span multiple hops, whereas general subgraph patterns are costly to choose, expensive to summarize, and difficult to reuse across different execution plans. Path patterns provide the smallest reusable multi-hop transitions whose aggregated statistics can be calculated offline and later consumed as a single transition during online estimation.

\noindent\textbf{\underline{$\mathcal{E}_{\mathrm{WAV}}$---Connection relation.}}
$\mathcal{E}_{\mathrm{WAV}} \subseteq \mathcal{V}_{\mathrm{WAV}} \times \mathcal{V}_{\mathrm{WAV}} \times \mathcal{P}_{\mathrm{WAV}}$ is a relation. There is a triple $(V_i, V_j, P) \in \mathcal{E}_{\mathrm{WAV}}$ that represents a kind of connection from a vertex in $V_i$ to a vertex in $V_j$ only if $\lambda_s(P) \in \Lambda(V_i)$, $\lambda_t(P) \in \Lambda(V_j)$, and there is a path in $G$ that starts from a vertex in $V_i$, ends at a vertex in $V_j$ and matches the path pattern $P$. The connection triples $(V_i, V_j, P) \in \mathcal{E}_{\mathrm{WAV}}$ form the basis on which the statistics in WAV are formulated. 

\noindent\textbf{\underline{$\mathcal{M}_{\mathrm{WAV}}$---Pattern statistics.}}
For $(V_i, V_j, P) \in \mathcal{E}_{\mathrm{WAV}}$, $u \in V_i$, and $v \in V_j$, let $M(P \mid u, v)$ be the set of matches of $P$ given that the source and target vertices of $P$ are assigned to $u$ and $v$, respectively. Certainly, it is not affordable to store all $M(P \mid u, v)$ completely. Actually, $\mathcal{M}_{\mathrm{WAV}}$ maintains different forms of statistics for $(V_i, V_j, P)$ depending on the class of $P$.

\emph{\underline{Case~1 (edge pattern statistics).}} If $P$ is an edge pattern, we maintain two forms of statistics for $(V_i, V_j, P)$. First, $V_i$ is divided into two complementary subsets $V'_i$ and $\overline{V'_i} = V_i \setminus V'_i$ (the division method will be presented later). For each $u \in V'_i$, we record the multiset
\begin{equation}\label{eqn:edge-pattern-neighbor-materialization}
    R(u, V_j, P) = \left\{v^{|M(P \mid u, v)|} \mid M(P \mid u, v) \ne \emptyset, v \in V_j\right\},
\end{equation}
where $|M(P \mid u, v)|$ is the multiplicity of $v$. $R(u, V_j, P)$ records the actual vertices connected to $u$ through paths in the pattern $P$ rather than statistics. For $\overline{V'_i}$, we record the aggregation
\begin{equation}\label{eqn:edge-pattern-neighbor-aggregation}
    \tau_{\mathrm{open}}\left(\overline{V'_i}, V_j, P\right) = \frac{\sum_{u \in \overline{V'_i}} \sum_{v \in V_j} |M(P \mid u, v)|}{\max\{|\overline{V'_i}|, 1\}}.
\end{equation}

Separating $V'_i$ from $\overline{V'_i}$ with respect to $P$ is to prevent the significant distortion between $\tau_{\mathrm{open}}(V'_i, \break V_j, P)$ and $\tau_{\mathrm{open}}(\overline{V'_i}, V_j, P)$ caused by the skewed vertices in $V'_i$. During online estimation, the actual vertices stored in $R(u, V_j, P)$ can be used to significantly reduce estimation errors. 

\emph{\underline{Case~2 (path pattern statistics).}} If $P$ is a path pattern, the multiset $R$ defined in Eq.~\eqref{eqn:edge-pattern-neighbor-materialization} can be too large to maintain. Therefore, we only record aggregated statistics. The first is the aggregation $\tau_{\mathrm{open}}(V_i, V_j, P)$ given in Eq.~\eqref{eqn:edge-pattern-neighbor-aggregation} for $\overline{V'_i} = V_i$; The other is
\begin{equation}\label{eqn:edge-pattern-closed-neighbor-aggregation}
    \tau_{\mathrm{close}}(V_i, V_j, P) = \frac{\sum_{u \in V_i} \sum_{v \in V_j} |M(P \mid u, v)| \mathbb{I}((v, u) \in E_G)}{\max\{|V_i|, 1\}},
\end{equation}
where $\mathbb{I}(\cdot)$ is the indicator function. The numerator in Eq.~\eqref{eqn:edge-pattern-closed-neighbor-aggregation} counts the number of matches in $M(P \mid u, v)$ that form cycles by closing $u$ and $v$.

The aggregation $\tau_{\mathrm{close}}(V_i, V_j, P)$ represents the average number of cycles in $G$ that start from a vertex $u \in V_i$, follow a path matching $P$ to a vertex $v \in V_j$, and return to $u$ through the closing edge $(v,u)$. It serves a different role from $\tau_{\mathrm{open}}(V_i, V_j, P)$ in cardinality estimation, that is, increasing the estimation accuracy for queries containing cycles formed by closing $P$. In particular, without $\tau_{\mathrm{close}}(V_i, V_j, P)$, this statistic can be approximated based on $\tau_{\mathrm{open}}(V_i, V_j, P)$ and an independently estimated closure probability, which usually introduces significant estimation errors~\cite{COLOR:DBLP:journals/pvldb/DeedsSKS24}.

\begin{figure}[t]
    \includegraphics[width=\linewidth]{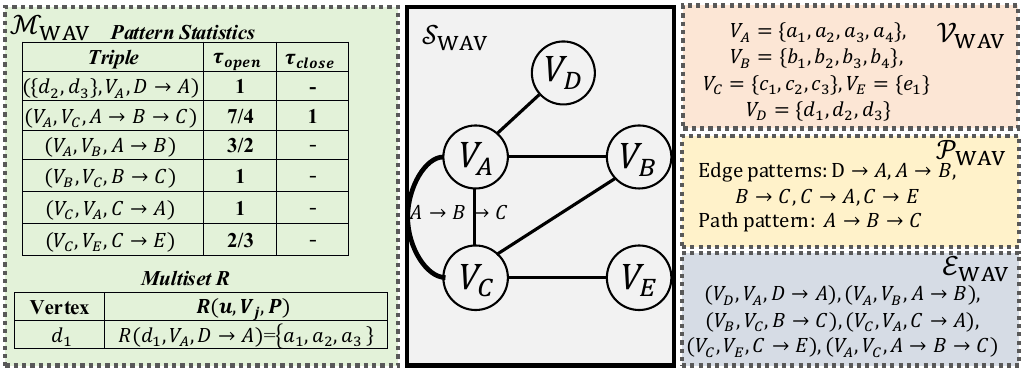}
    \caption{Example of WAV summary.}
    \label{fig:wav-summary}
\end{figure}

\begin{example}
    Figure~\ref{fig:wav-summary} shows a WAV summary created for the data graph and the workload in Figure~\ref{fig:asc-example}, which is composed of the following elements.
    
    \underline{$\mathcal{V}_{\mathrm{WAV}}$.}
    The vertex groups include $V_A = \{a_1, a_2, a_3, a_4\}$, $V_B = \{b_1, b_2, b_3, b_4\}$, $V_C = \{c_1, c_2, c_3\}$, $V_D = \{d_1, d_2, d_3\}$, and $V_E = \{e_1\}$.
    
    \underline{$\mathcal{P}_{\mathrm{WAV}}$.}
    The selected edge patterns include $D \to A$, $A \to B$, $B \to C$, $C \to A$, $C \to E$, and the selected path patterns include $A \to B \to C$.
    
    \underline{$\mathcal{E}_{\mathrm{WAV}}$.}
    The relation $\mathcal{E}_{\mathrm{WAV}}$ includes the triples $(V_D, V_A, D \to A)$, $(V_A, V_B, A \to B)$, $(V_B, V_C, B \to C)$, $(V_C, V_A, C \to A)$, $(V_C, V_E, C \to E)$, and $(V_A, V_C, A \to B \to C)$. These triples are graphically labeled in the summary.
    
    \underline{$\mathcal{M}_{\mathrm{WAV}}$.}
    The statistics in $\mathcal{M}_{\mathrm{WAV}}$ are listed in Fig.~\ref{fig:wav-summary}. Taking the triple $(V_D, V_A, D \to A)$ for example, $V_D$ is divided into $V'_D = \{d_1\}$ and $\overline{V'_D} = \{d_2, d_3\}$. We have $R(d_1, V_A, D \to A) = \{a_1, a_2, a_3\}$ and $\tau_{\mathrm{open}}(\overline{V'_D}, V_A, D \to A) = 2/2 = 1$. Taking the triple $(V_A, V_C, A \to B \to C)$ for example, seven paths matching the pattern $A \to B \to C$ connect $V_A$ to $V_C$, and four of them form cycles. Thus, $\tau_{\mathrm{open}}(V_A, V_C, A \to B \to C) = 7/4$ and $\tau_{\mathrm{close}}(V_A, V_C, A \to B \to C) = 4/4 = 1$.
\end{example}

\section{Construction of the WAV Summary}
\label{sec:summary-construction}

Given a data graph $G$, a query workload $W$, and a storage budget $B$, the process of creating the optimal WAV summary whose space overhead does not exceed $B$ is outlined below.

\begin{description}[leftmargin=2em]
    \item[C1.] Partition $V_G$ into $K$ disjoint subsets, where $K$ is a hyperparameter. Each subset forms a vertex group in $\mathcal{V}_{\mathrm{WAV}}$.
    \item[C2.]  Extract candidate path patterns from $G$ and $W$.
    \item[C3.]  Formulate an integer program and solve it to obtain the optimal set $\mathcal{P}_{\mathrm{WAV}}$ of patterns and the optimal connection relation $\mathcal{E}_{\mathrm{WAV}} \subseteq \mathcal{V}_{\mathrm{WAV}} \times \mathcal{V}_{\mathrm{WAV}} \times \mathcal{P}_{\mathrm{WAV}}$.
    \item[C4.]  Calculate statistics.
\end{description}

\subsection{Vertex Grouping (C1)}
\label{subsec:vertex-grouping}

The objective of vertex grouping is to group vertices with similar workload-relevant structural behavior into the same group. This is basically consistent with the design of vertex grouping methods in existing summaries. Therefore, we follow the quasi-stable coloring method proposed in \cite{QuasiStableColoring:DBLP:journals/pvldb/KayaliS22}, based on which we make some extensions: First, the impact of the query workload is considered in vertex grouping. Second, unlike existing methods that determine the number of vertex groups depending on data distributions, our method relies on a prespecified number $K$ of vertex groups. This enables direct control on the compression ratio of the summary. Third, as a side product of the prespecified $K$, the vertices in a group are not required to have the same label.

The vertex grouping procedure basically follows the quasi-stable coloring method~\cite{QuasiStableColoring:DBLP:journals/pvldb/KayaliS22}. First, an initial set $\mathcal{V}$ of vertex groups with $|\mathcal{V}| \le K$ is created using degree-based partitioning~\cite{COLOR:DBLP:journals/pvldb/DeedsSKS24}, which repeatedly splits the group with the largest degree dispersion by the mean total degree. Next, the vertex groups in $\mathcal{V}$ are iteratively divided until $K$ groups are obtained. In each iteration, a vertex group is selected greedily and divided into two groups. To select the group for division, we first calculate a score for each ordered pair of groups $(V_i, V_j)$ where $V_i, V_j \in \mathcal{V}$ and $V_i \ne V_j$:
\begin{equation}\label{eqn:score-function}
    s(V_i, V_j) = \left(\max_{v \in V_i} d(v, V_j) - \min_{v \in V_i} d(v, V_j)\right) \operatorname{freq}(\Lambda(V_i), \Lambda(V_j)),
\end{equation}
where $d(v, V_j)$ is the number of neighbors of $v$ in $V_j$, and $\operatorname{freq}(\Lambda(V_i), \Lambda(V_j))$ is the total number of query edges in the workload $W$ such that one endpoint has a label in $\Lambda(V_i)$ and the other endpoint has a label in $\Lambda(V_j)$. The formulation of $s(V_i, V_j)$ is explained as follows: (1) The factor $\max_{v \in V_i} d(v, V_j) - \min_{v \in V_i} d(v, V_j)$ in Eq.~\eqref{eqn:score-function} measures the heterogeneity of the vertices in $V_i$ in terms of their adjacency to the vertices in $V_j$, which has been adopted in \textsc{Color}~\cite{COLOR:DBLP:journals/pvldb/DeedsSKS24} to select divisible vertex groups. (2) The factor $\operatorname{freq}(\Lambda(V_i), \Lambda(V_j))$ in Eq.~\eqref{eqn:score-function} is used as the weight supported by the workload: the larger $\operatorname{freq}(\Lambda(V_i), \Lambda(V_j))$ is, the more important $V_i$ is. The introduction of this workload-dependent weight is the key difference between our vertex grouping method and the existing ones.

For the ordered pair $(V_i, V_j)$ with the highest score, $V_i$ is selected and divided into two complementary subsets $V^1_i$ and $V^2_i$, according to the mean $\bar{d}$ of $d(v, V_j)$ for all $v \in V_i$. In particular, $V^1_i = \{v \in V_i \mid d(v, V_j) \le \bar{d}\}$ and $V^2_i = \{v \in V_i \mid d(v, V_j) > \bar{d}\}$. If $V^1_i \ne \emptyset$ and $V^2_i \ne \emptyset$, $V_i$ is substituted with $V^1_i$ and $V^2_i$.

Finally, the procedure returns $\mathcal{V}$ as $\mathcal{V}_{\mathrm{WAV}}$ when $|\mathcal{V}| = K$ or no group can be divided.

\subsection{Candidate Path Pattern Extraction (C2)}
\label{subsec:candidate-path-pattern-extraction}

The WAV summary uses path patterns, including edge patterns and multi-hop path patterns, extracted from the data graph $G$ and the query workload $W$.

\textit{\underline{Candidate edge patterns.}}
All edge patterns are extracted from the data graph $G$. An edge pattern $X \to Y$ is selected as a candidate if and only if there is an edge $(u, v) \in E_G$ such that $l_G(u) = X$ and $l_G(v) = Y$. Because edge patterns serve as the smallest units to form an online cardinality estimation plan, we include all candidate edge patterns in the set $\mathcal{P}_{\mathrm{WAV}}$.

\textit{\underline{Candidate multi-hop path patterns.}}
Unlike edge patterns, it is unaffordable to extract and maintain all multi-hop path patterns as the number of multi-hop path patterns grows exponentially with the maximum path length. In practice, we set a threshold $\ell_{\max} > 1$ on the maximum path length. Multi-hop path patterns are extracted from the workload $W$. A multi-hop path pattern $X_1 \to X_2 \to \dots \to X_n$ is selected as a candidate if and only if $2 < n \le \ell_{\max} + 1$ and there is a path $v_1 \to v_2 \to \dots \to v_n$ in a query $Q \in W$ such that $l_Q(v_i) = X_i$ for $i = 1, 2, \dots, n$.

Although \textsc{PathCE}~\cite{PathCE:DBLP:journals/pvldb/WangYL25} also uses path patterns, its patterns are extracted from the data graph rather than from query workloads. This data-driven design is effective for summarizing frequent paths in the data graph. However, given a fixed storage budget, it may spend excessive space on path patterns frequently occurring in the data graph yet irrelevant to users' queries, while infrequent but query-critical path patterns are not stored. WAV instead adopts the workload-driven design: each candidate pattern must be induced by an actual query and is evaluated by the workload-relevant residual error it can eliminate, as will be presented in the next subsection.

\subsection{Principled Configuration of Summary (C3)}
\label{subsec:principled-summary-configuration}

Based on the vertex groups $\mathcal{V}_{\mathrm{WAV}}$ and the extracted candidate path patterns, we propose a principled approach to configuring other elements $\mathcal{P}_{\mathrm{WAV}}$, $\mathcal{E}_{\mathrm{WAV}}$, and $\mathcal{M}_{\mathrm{WAV}}$ of the summary within the storage budget $B$. In this approach, we first formulate the benefit of a summary configuration that represents the reduced cardinality estimation error resulting from this configuration. Then, the problem of finding the optimal summary configuration is formulated as an integer program. By solving the integer program, we obtain the optimal summary configuration within the storage budget $B$.

\subsubsection{Summary Configurations}
To form a summary configuration, we first select the path patterns $\mathcal{P}_{\mathrm{WAV}}$ from the candidates, followed by determining $\mathcal{E}_{\mathrm{WAV}}$ and $\mathcal{M}_{\mathrm{WAV}}$.

Recall that all candidate edge patterns must be included in $\mathcal{P}_{\mathrm{WAV}}$ because all candidate edge patterns are extracted from the data graph $G$ and are the smallest units of online cardinality estimation plans. Therefore, every valid triple $(V_i, V_j, P)$ must belong to $\mathcal{E}_{\mathrm{WAV}}$. The only thing to decide is what statistics should be stored for $(V_i, V_j, P)$ in $\mathcal{M}_{\mathrm{WAV}}$. In particular, for which vertex $u \in V_i$, should the multiset $R(u, V_j, P)$ be stored?

Not all candidate multi-hop path patterns are necessary to be selected. If a candidate multi-hop path pattern $P$ is selected, every valid triple $(V_i, V_j, P)$ must belong to $\mathcal{E}_{\mathrm{WAV}}$, and $\tau_{\mathrm{open}}(V_i, V_j, P)$ and $\tau_{\mathrm{close}}(V_i, V_j, P)$ must be included in $\mathcal{M}_{\mathrm{WAV}}$. Therefore, the key point is to decide whether a candidate multi-hop path pattern should be selected.

Let $\mathcal{T} = \{(u, V_j, P) \mid P \text{ is an edge pattern}, (V_i, V_j, P) \in \mathcal{E}_{\mathrm{WAV}}, u \in V_i\}$. For $t \in \mathcal{T}$, let $x_t \in \{0, 1\}$ be a variable such that $x_t = 1$ if and only if $t$ is selected. Let $\mathcal{P}$ be the set of all candidate multi-hop path patterns. For $P \in \mathcal{P}$, let $y_P \in \{0, 1\}$ be a variable such that $y_P = 1$ if and only if $P$ is selected. Therefore, a summary configuration can be uniquely determined by $x_t|_{t \in \mathcal{T}}$ and $y_P|_{P \in \mathcal{P}}$.

\subsubsection{Benefit of Summary Configuration}

Formulating the benefit of a summary configuration to represent the reduced cardinality estimation error is a difficult problem itself for several reasons.

\emph{Difficulty~1.} Although the end-to-end cardinality estimation error can be reduced by including a pattern, this relationship is difficult to represent because it is affected by the estimation plan, the relationships between this pattern and others, the forms of statistics associated with the pattern, and many other underlying factors.

\emph{Difficulty~2.} A pattern usually induces various forms of statistics. Different forms of statistics have different usages in cardinality estimation and have different impacts on reducing the estimation error. The raw error reductions resulting from different forms of statistics have different scales and meanings, and therefore cannot be straightforwardly combined in the formulation of benefit.

To overcome these difficulties, rather than formulating the global benefit of a summary configuration, we formulate the local benefit for each element in $\mathcal{T}$ and $\mathcal{P}$. Therefore, the benefit of a summary configuration can be formulated as $\sum_{t \in \mathcal{T}} b(t) x_t + \sum_{P \in \mathcal{P}} b(P) y_P$, where $b(t)$ is the local benefit of $t$, and $b(P)$ is the local benefit of $P$. The local benefits $b(t)$ and $b(P)$ represent the local errors reduced by selecting $t$ and $P$ in the summary, respectively. In the following, we describe the design of $b(t)$ and $b(P)$.

\noindent\textbf{\underline{Design of local benefit $\boldsymbol{b(t)}$.}}
For $t = (u, V_j, P) \in \mathcal{T}$, the design of the local benefit $b(t)$ relies on answering the question: if $|R(u, V_j, P)|$ is not stored, how to approximate it? how much error is introduced by the approximation? According to Eq.~\eqref{eqn:edge-pattern-neighbor-materialization}, we have $|R(u, V_j, P)| = \sum_{v \in V_j} |M(P \mid u, v)|$, which is the number of paths from $u$ to the vertices in $V_j$ following paths that match $P$. If $|R(u, V_j, P)|$ is not known, it can be approximated by the group-average statistic $\tau_{\mathrm{open}}(V_i, V_j, P)$. The approximation error is defined as
\begin{equation}
    \label{eqn:source-skew}
    \Delta_{\mathrm{group}}(u, V_j, P) := \left( |R(u, V_j, P)| - \tau_{\mathrm{open}}(V_i, V_j, P) \right)^2.
\end{equation}
A large $\Delta_{\mathrm{group}}(u, V_j, P)$ indicates that storing $R(u, V_j, P)$ tends to locally avoid the large approximation error of the group-average estimation.

\begin{example}
    Consider the edge pattern $D \to A$ from $V_D$ to $V_A$ in Figure~\ref{fig:wav-summary}. For the source vertex $d_1 \in V_D$, we have $R(d_1, V_A, D \to A) = \{a_1, a_2, a_3\}$, so $|R(d_1, V_A, D \to A)| = 3$. The group-average estimate is $\tau_{\mathrm{open}}(V_D, V_A, D\to A)=5/3$. Thus, the approximation error is $\Delta_{\mathrm{group}}(d_1, V_A, D \to A) = (3 - \tfrac{5}{3})^2 = 16/9$.
\end{example}

The reason for storing $R(u, V_j, P)$ rather than $|R(u, V_j, P)|$ in the WAV summary is that the destination vertex $v$ of a matching path of $P$ can become the source vertex that matches the source of the next path pattern. After using a path ending in $V_j$, the estimator needs to know which vertices in $V_j$ receive the current partial estimate. The value $|R(u,V_j,P)|$ only gives the number of reachable endpoints and would still force the estimator to spread the current partial estimate uniformly over $V_j$. In contrast, $R(u,V_j,P)$ identifies the actual reachable endpoints, allowing the next step to propagate the partial estimate more accurately. 

Note that all $\Delta_{\mathrm{group}}(u, V_j, P)$ have varying scales. Therefore, we normalize $\Delta_{\mathrm{group}}(u, V_j, P)$ to the range $[0, 1]$ as
\begin{equation}
    \tilde\Delta_{\mathrm{group}}(u, V_j, P) := \frac{\Delta_{\mathrm{group}}(u, V_j, P)}{\sum_{v \in V_i} \Delta_{\mathrm{group}}(v, V_j, P)}.
\end{equation}
The local benefit of $(u, V_j, P)$ is determined primarily by $\tilde\Delta_{\mathrm{group}}(u,V_j,P)$. In addition, if $P$ appears frequently in the query workload $W$, this benefit should be strengthened. Let $f(P, W)$ be the fraction of queries in $W$ in which $P$ appears. Therefore, the benefit of $(u, V_j, P)$ is defined as
\begin{equation}
    \label{eqn:source-record-benefit}
    b(u, V_j, P) := f(P, W) \tilde{\Delta}_{\mathrm{group}}(u, V_j, P),
\end{equation}
which represents the total normalized approximation error $\tilde{\Delta}_{\mathrm{group}}(u, V_j, P)$ avoided during cardinality estimation for all queries in $W$.

\noindent\textbf{\underline{Design of local benefit $\boldsymbol{b(P)}$.}}
For a multi-hop path pattern $P \in \mathcal{P}$, the local benefit of $P$ is defined similarly. If $P$ is not selected, none of the statistics $\tau_{\mathrm{open}}(V_i, V_j, P)$ and $\tau_{\mathrm{close}}(V_i, V_j, P)$ related to $P$ will be stored. The design of $b(P)$ relies on answering the question: if $\tau_{\mathrm{open}}(V_i, V_j, P)$ and $\tau_{\mathrm{close}}(V_i, V_j, P)$ are not stored, how to approximate them? how much error is introduced by the approximation?

\emph{\underline{(1) Approximation error of path chaining.}}
If $\tau_{\mathrm{open}}(V_i, V_k, P)$ is not stored, it is approximated by
\begin{equation}
    \label{eqn:independent-path-composition}
    \widehat{\tau}_{\mathrm{chain}}(V_i, V_k, P) := \sum_{V_j \in \mathcal{V}_{\mathrm{WAV}}} \tau_{\mathrm{open}}(V_i, V_j, P_1) \tau_{\mathrm{open}}(V_j, V_k, P_2),
\end{equation}
where $P_1$ is a path pattern from $V_i$ to $V_j$, $P_2$ is a path pattern from $V_j$ to $V_k$, and $P$ is the concatenation of $P_1$ and $P_2$ (path chain). The approximation error is defined as the squared error between $\tau_{\mathrm{open}}(V_i, V_k, P)$ and $\widehat{\tau}_{\mathrm{chain}}(V_i, V_k, P)$, that is,
\begin{equation}
    \label{eqn:chain-composition-bias}
    \Delta_{\mathrm{chain}}(V_i, V_k, P) := \left( \tau_{\mathrm{open}}(V_i, V_k, P) - \widehat{\tau}_{\mathrm{chain}}(V_i, V_k, P) \right)^2.
\end{equation}
A larger $\Delta_{\mathrm{chain}}( V_i, V_k,P)$ indicates that storing $\tau_{\mathrm{open}}(V_i, V_k, P)$ tends to locally avoid a large approximation error resulting from path chaining.

\begin{example}
    Consider the path pattern $A \to B \to C$ from $V_A$ to $V_C$ in Figure~\ref{fig:wav-summary}. In the data graph, there are seven paths from $V_A$ to $V_C$ that match the pattern $A \to B \to C$, so $\tau_{\mathrm{open}}(V_A, V_C, A \to B \to C) = 7/4$. However, the path chaining approximation is
    \begin{equation*}
        \hat{\tau}_{\mathrm{chain}}(V_A, V_C, A \to B \to C) = \tau_{\mathrm{open}}(V_A, V_B, A \to B) \tau_{\mathrm{open}}(V_B, V_C, B \to C) = \tfrac{3}{2} \cdot 1 = 3/2.
    \end{equation*}
    Thus, the approximation error of path chaining is $\Delta_{\mathrm{chain}}(V_A, V_C, A \to B \to C) = 1/16$.
\end{example}

Then, $\Delta_{\mathrm{chain}}(V_i, V_j, P)$ is normalized as
\begin{equation}
    \tilde\Delta_{\mathrm{chain}}(V_i, V_j, P) := \frac{\Delta_{\mathrm{chain}}(V_i, V_j, P)}{\Delta_{\mathrm{chain}}(V_i, V_j, P) + \sum_{v \in V_i} \Delta_{\mathrm{group}}(v, V_j, P)}.
\end{equation}
The rationale behind this normalization is to keep the normalization scale consistent with that of $\tilde\Delta_{\mathrm{group}}(u, V_j, P)$ for $u \in V_i$ whose denominator is defined with respect to the same triple $(V_i, V_j, P)$. Similarly, $\tilde\Delta_{\mathrm{chain}}(V_i, V_j, P)$ is normalized with respect to the triple $(V_i, V_j, P)$ rather than over all triples. The denominator of $\tilde\Delta_{\mathrm{chain}}(V_i, V_j, P)$ combines the approximation error of path chaining, measured by $\Delta_{\mathrm{chain}}(V_i, V_j, P)$, and the approximation error of group average, measured by $\sum_{u \in V_i} \Delta_{\mathrm{group}}(u, V_j, P)$. Thus, $\tilde\Delta_{\mathrm{chain}}(V_i, V_j, P)$ measures the relative importance of path-chaining error when estimating $\tau_{\mathrm{open}}(V_i, V_j, P)$.

\emph{\underline{(2) Approximation uncertainty of path closing rate.}}
The fraction $\tau_{\mathrm{close}}(V_i, V_j, P)/\tau_{\mathrm{open}}(V_i, V_j, P)$ measures the rate at which a path that starts from a vertex $u \in V_i$, ends at a vertex $v \in V_j$, and matches $P$ forms a cycle with the edge $(v, u)$. If $\tau_{\mathrm{close}}(V_i, V_j, P)$ is not stored, this rate can be estimated by sampling: randomly sample $n$ paths that start at a vertex in $V_i$, end at a vertex in $V_j$, and match $P$, and count the number $m$ of samples that induce cycles. The fraction $m/n$ is an estimator of $\tau_{\mathrm{close}}(V_i, V_j, P)/\tau_{\mathrm{open}}(V_i, V_j, P)$. The uncertainty of this estimator can be measured by its variance
\begin{equation}
    \label{eqn:closure-uncertainty}
    \Delta_{\mathrm{close}}(V_i, V_j,P) := \operatorname{Var}\left(\frac{m}{n}\right) = \frac{1}{n} \cdot \frac{m}{n} \left(1 - \frac{m}{n}\right) = \frac{m (n - m)}{n^3}.
\end{equation}
A large $\Delta_{\mathrm{close}}( V_i, V_j, P)$ indicates that storing $\tau_{\mathrm{close}}(V_i, V_j, P)$ tends to locally avoid the high uncertainty of path closing rate estimation.

\begin{example}
    Consider again the path pattern $A \to B \to C$ from $V_A$ to $V_C$ in Figure~\ref{fig:wav-summary}. This path pattern may be closed by the edge $C\to A$. Suppose $n = 20$ and $m = 10$. The approximation uncertainty of the estimated path closing rate is $\Delta_{\mathrm{close}}(V_A, V_C, A \to B \to C) = \frac{1}{20} \times \frac{10}{20} \times \left(1 - \frac{10}{20}\right) = \frac{1}{80}$.
\end{example}

The quantity $\Delta_{\mathrm{close}}(V_i, V_j, P)$ is already scaled by the number of sampled paths supporting the corresponding closure estimate. Therefore, no additional normalization is needed. A straightforward definition of the local benefit $b(P)$ is
\begin{equation*}
    b(P) := f(P, W) \sum_{(V_i, V_j, P)} \tilde\Delta_{\mathrm{chain}}(V_i, V_j, P) + \Delta_{\mathrm{close}}(V_i, V_j, P),
\end{equation*}
where $f(P, W)$ is also the fraction of queries in $W$ in which $P$ appears. This straightforward definition faces two problems. First, $\tilde\Delta_{\mathrm{chain}}(V_i, V_j, P)$ and $\Delta_{\mathrm{close}}(V_i, V_j, P)$ are not independent. Adding them would count the contribution of $(V_i, V_j, P)$ twice. Instead, we use $\max\{\tilde\Delta_{\mathrm{chain}}(V_i, V_j, P), \Delta_{\mathrm{close}}(V_i, V_j, P)\}$. Second, summing over all triples $(V_i, V_j, P)$ related to $P$ may over-reward $P$ if $P$ is related to many triples $(V_i, V_j, P)$ but most of them have small values of $\max\{\tilde\Delta_{\mathrm{chain}}(V_i, V_j, P), \Delta_{\mathrm{close}}(V_i, V_j, P)\}$.

To address these issues, we revise the definition of $b(P)$. Let $\mathcal{T}_P$ be the set of nontrivial triples $(V_i, V_j, P)$ such that $\sum_{u \in V_i} \sum_{v \in V_j} |M(P \mid u, v)| > 0$. The definition of $b(P)$ is revised as
\begin{equation}
    b(P) := f(P, W) \cdot \underbrace{\max_{\substack{I \subseteq \mathcal{T}_P\\|I| = \left\lceil \sqrt{|\mathcal{T}_P|} \right\rceil}} \sum_{(V_i, V_j, P) \in I} \max\left\{\tilde\Delta_{\mathrm{chain}}(V_i, V_j, P), \Delta_{\mathrm{close}}(V_i, V_j, P)\right\}}_{\text{Sum of top-}\left\lceil \sqrt{|\mathcal{T}_P|} \right\rceil}.
\end{equation}

\subsubsection{Integer Program}

For $t = (u, V_j, P) \in \mathcal{T}$, let $c_t$ be the storage cost of $R(u, V_j, P)$. For $P \in \mathcal{P}$, let $c_P$ be the total storage cost of all statistics $\tau_{\mathrm{open}}(V_i, V_j, P)$ and $\tau_{\mathrm{close}}(V_i, V_j, P)$ related to $P$. The problem of finding the optimal configuration can be formulated as the following integer program.
\begin{equation}
    \begin{aligned}
        \max\quad & \sum_{t \in \mathcal{T}} b(t) x_t + \sum_{P \in \mathcal{P}} b(P) y_P \\
        \text{s.t.}\quad & \sum_{t \in \mathcal{T}} c_t x_t + \sum_{P \in \mathcal{P}} c_P y_P \le B, \\
        & x_t \in \{0, 1\} & \text{for all } t \in \mathcal{T}, \\
        & y_P \in \{0, 1\} & \text{for all } P \in \mathcal{P}.
    \end{aligned}
    \label{eqn:wav-budget-objective}
\end{equation}

The solution of the integer program determines the optional statistics of the summary as follows. Each selected $P \in \mathcal{P}$ is included in $\mathcal{P}_{\mathrm{WAV}}$. The triples $\{(V_i, V_j, P) \mid (V_i, V_j, P) \in \mathcal{T}_P\}$ are included in $\mathcal{E}_{\mathrm{WAV}}$, and the corresponding $\tau_{\mathrm{open}}(V_i, V_j, P)$ and $\tau_{\mathrm{close}}(V_i, V_j, P)$ are stored in $\mathcal{M}_{\mathrm{WAV}}$. For each selected $t = (u, V_j, P')$, $R(u, V_j, P')$ is stored in $\mathcal{M}_{\mathrm{WAV}}$.

The integer program represents a 0--1 knapsack problem over heterogeneous optional objects which is NP-hard in general~\cite{Knapsack:DBLP:books/daglib/0010031}. Therefore, the optimal solution cannot be obtained in polynomial time unless P = NP. Instead, we find a suboptimal solution using the following method.

Let $\lambda \in \mathbb{R}$, $x_t(\lambda) = \mathbb{I}(b(t) > \lambda c_t)$ for all $t \in \mathcal{T}$, and $y_P(\lambda) = \mathbb{I}(b(P) > \lambda c_P)$ for all $P \in \mathcal{P}$, where $\mathbb{I}(\cdot)$ is an indicator function. We have the following rules for object selection: $t$ is selected if $x_t(\lambda) = 1$; $P$ is selected if $y_P(\lambda) = 1$. For a fixed $\lambda$, $x_t(\lambda)$ for all $t \in \mathcal{T}$ and $y_P(\lambda)$ for all $P \in \mathcal{P}$ maximize the Lagrangian relaxation of Eq.~\eqref{eqn:wav-budget-objective}. Then, we find a value of $\lambda$ that makes the selected objects fit in the storage budget, that is, $\sum_{t \in \mathcal{T}} c_t x_t(\lambda) + \sum_{P \in \mathcal{P}} c_P y_P(\lambda) \le B$.

Since increasing $\lambda$ can only remove selected objects, the total cost of the selected objects is non-increasing in $\lambda$. Therefore, we can find the optimal $\lambda$ by a binary search on the sorted set of benefit-cost ratios $\{b(t)/c_t\mid t \in \mathcal{T}\} \cup \{b(P)/c_P \mid P \in \mathcal{P}\}$. This is equivalent to sorting all optional objects by benefit-cost ratio and choosing the longest prefix whose total cost is at most $B$. The resulting configuration is feasible, but it is not necessarily optimal for the original integer program. The approximation error can be bounded by the unused storage budget.

\begin{theorem}\label{thm:residual-budget}
    Let $\lambda$ be the threshold used by the WAV summary, and let $O^*$ be the optimum of the objective of Eq.~\eqref{eqn:wav-budget-objective}. If the selected objects satisfy the budget constraint, we have
    \begin{equation}
        0 \le O^* - \sum_{t \in \mathcal{T}} b(t) x_t(\lambda) - \sum_{P \in \mathcal{P}} b(P) y_P(\lambda) \le \lambda \left(B - \sum_{t \in \mathcal{T}} c_t x_t(\lambda) - \sum_{P \in \mathcal{P}} c_P y_P(\lambda)\right).
    \end{equation}
\end{theorem}

The proof is given in Appendix~\ref{apx:relaxed-allocation}. This certificate can be calculated after selecting $\lambda$. In practice, the costs of individual objects are small compared to $B$, so the selected prefix of objects usually leaves little unused budget, making the upper bound small.

\subsection{Time Complexity}
\label{subsec:summary-construction-complexity}

We analyze the time complexity in Appendix~\ref{apx:complexity-construction}. Given the data graph $G$, the query workload $W$, and the storage budget $B$, the WAV summary is constructed in $O(|E_G| + \sum_{P \in \mathcal{P}} \operatorname{card}(P, G) + N \log N)$ time for a fixed number $K$ of vertex groups, where $N = |\mathcal{T}| + |\mathcal{P}|$ is the number of variables in the integer program.

\section{The \textsc{WavSC} Estimator}
\label{sec:wavsc-estimator}

Let $\mathcal{S}_{\mathrm{WAV}} = (\mathcal{V}_{\mathrm{WAV}}, \mathcal{P}_{\mathrm{WAV}}, \mathcal{E}_{\mathrm{WAV}}, \mathcal{M}_{\mathrm{WAV}})$ be the WAV summary constructed for the data graph $G$ and the query workload $W$. In this section, we propose an estimator called \textsc{WavSC} that approximates $\operatorname{card}(Q, G)$ for a query $Q$ using $\mathcal{S}_{\mathrm{WAV}}$. \textsc{WavSC} only accesses $\mathcal{S}_{\mathrm{WAV}}$ and does not need to access $G$.

\subsection{Overview}

We begin with an example to show how to approximate $\operatorname{card}(Q, G)$ using the WAV summary $\mathcal{S}_{\mathrm{WAV}}$.

\begin{example}\label{eg:wavsc-example}
    Consider the query graph $Q$ in Fig.~\ref{fig:query-graphs} and the WAV summary  in Fig.~\ref{fig:wav-summary}. Suppose that $Q$ is decomposed into two paths $u_1 \to u_2$ (in pattern $D \to A$) and $u_2 \to u_3 \to u_4$ (in pattern $A \to B \to C$) and a backward edge $u_4 \to u_2$ (in pattern $C \to A$), a match of $Q$ can be obtained using the following query plan.
        
    \textit{(1) Extension through the query path $u_1 \to u_2$.} We start from a vertex $v$ labeled $D$ that matches $u_1$. Following a path that starts from $v$ and matches $u_1 \to u_2$, we reach a vertex $v'$ labeled $A$ that matches $u_2$.
    
    \textit{(2) Extension through the query path $u_2 \to u_3 \to u_4$.} Following a path that starts from $v'$ and matches $u_2 \to u_3 \to u_4$, we reach a vertex $v''$ labeled $C$ that matches $u_4$.
    
    \textit{(3) Closure check through the backward query edge $u_4 \to u_2$.} If $v''$ is adjacent to $v'$, we obtain a match of $Q$.
    
    This plan induces the following process of approximating $\operatorname{card}(Q, G)$.
    
    (1) The number of vertices $v$ that match $u_1$ is $|V_D|$ because all vertices labeled $D$ are summarized as the vertex group $V_D$.
    
    (2) The number of extensions from $v$ to $v'$ through the query path $u_1 \to u_2$ is estimated as follows. The pattern of $u_1 \to u_2$ is $D \to A$. In the summary, $(V_D, V_A, D \to A)$ is the only triple related to the pattern $D \to A$. Note that $V_D = \{d_1, d_2, d_3\}$. For $d_1 \in V_D$, the summary stores $R(d_1, V_A, D \to A) = \{a_1, a_2, a_3\}$. Therefore, three such extensions start from $d_1$. For $d_2, d_3 \in V_D \setminus \{d_1\}$, the summary stores $\tau_{\mathrm{open}}(\{d_2, d_3\}, V_A, D \to A) = 1$ indicating that one such extension starts from $d_2$ or $d_3$ on average. In total, there are $3 + 2 \times 1 = 5$ such extensions, three of which reach the vertices $a_1$, $a_2$, and $a_3$.
    
    (3) The number of extensions from $v$ to $v''$ through the query paths $u_1 \to u_2$ and $u_2 \to u_3 \to u_4$ is estimated as follows. The previous five extensions reach the vertices in $V_A$, including $a_1, a_2, a_3$ which must be reached. The pattern of $u_2 \to u_3 \to u_4$ is $A \to B \to C$, and $(V_A, V_C, A \to B \to C)$ is the only triple related to the pattern $A \to B \to C$. The summary only stores $\tau_{\mathrm{open}}(V_A, V_C, A \to B \to C) = \frac{7}{4}$ and $\tau_{\mathrm{close}}(V_A, V_C, A \to B \to C) = 1$. $\tau_{\mathrm{open}}(V_A, V_C, A \to B \to C) = \frac{7}{4}$ indicates that from each vertex in $V_A$, there are $\frac{7}{4}$ extensions on average through the pattern $A \to B \to C$. Therefore, there are totally $5 \times \frac{7}{4} = \frac{35}{4}$ such extensions through the query paths $u_1 \to u_2$ and $u_2 \to u_3 \to u_4$. However, not all of them can pass the closure check through the backward query edge $u_4 \to u_2$. Thanks to the statistic $\tau_{\mathrm{close}}(V_A, V_C, A \to B \to C) = 1$, we know that from each vertex in $V_A$, there is one extension on average through the pattern $A \to B \to C$, followed by the backward edge $C \to A$. Therefore, $\operatorname{card}(Q, G)$ is estimated by $5 \times 1 = 5$.
\end{example}

This example shows the main design issues of the \textsc{WavSC} estimator: the composition of an estimation plan and how to generate an optimal plan. These issues will be detailed next.

\subsection{Estimation Plans}
\label{subsec:estimation-plans}

\noindent\underline{\textbf{Composition of estimation plan.}}
An estimation plan for $\operatorname{card}(Q, G)$ is formed based on a decomposition of the query graph $Q$.

\begin{definition}[Query decomposition]
    A decomposition of a query graph $Q$ is a set of edge-disjoint paths in $Q$ such that every edge of $Q$ is contained in exactly one path in the decomposition.
\end{definition}

A decomposition of $Q$ specifies the query paths to be used in the estimation of $\operatorname{card}(Q, G)$. A decomposition is \emph{valid} if the pattern of every path in it must belong to the set $\mathcal{P}_{\mathrm{WAV}}$ of path patterns in the summary. This condition ensures that the occurrences of every decomposed query path can be evaluated using the statistics stored in the WAV summary. Moreover, a valid decomposition of $Q$ always exists because the set of all edges in $Q$ is a valid decomposition, although it is usually suboptimal. In Example~\ref{eg:wavsc-example}, the query graph $Q$ is decomposed into three paths $u_1$---$u_2$, $u_2$---$u_3$---$u_4$, and $u_4$---$u_2$.

Based on the WAV summary and a valid decomposition of $Q$, an estimation plan is created for $\operatorname{card}(Q, G)$. First, the plan determines the order and orientation of the paths in the decomposition, which specify how these paths are processed during estimation. Let $P_1, P_2, \dots, P_n$ be the ordered paths in the decomposition. The orientation of each path $P_i$ determines the source $s(P_i)$ and the target $t(P_i)$ of $P_i$.

\begin{definition}[Path order]
    The order of paths must satisfy two constraints: 1) For $i > 1$, the source of the path $P_i$ must appear in $P_1, P_2, \dots, P_{i - 1}$, so that the query subgraph induced by $P_1, P_2, \dots, P_{i - 1}$ is connected. 2) For $i \ge 1$, all paths after $P_i$ in the order that have one endpoint that is an internal vertex of $P_i$ and have the other endpoint on some path in $P_1, P_2, \dots, P_{i - 1}$ must appear consecutively and immediately after $P_i$ in the order. This constraint ensures that all remaining paths do not start or end at any internal vertex of $P_i$.
\end{definition}

In Example~\ref{eg:wavsc-example}, the decomposed query paths of $Q$ are ordered and oriented as $u_1 \to u_2$, $u_2 \to u_3 \to u_4$, and $u_4 \to u_2$.

Next, two kinds of operators in the plan, \emph{extension} and \emph{closure check}, are created according to the order and orientation of the paths. In particular, for each ordered path $P_i$, an extension operator or a closure check operator is created.

\underline{\emph{Extension operator.}} If the target $t(P_i)$ does not appear in the preceding paths $P_1, P_2, \dots, P_{i - 1}$, $P_i$ is an extension path, so an extension operator is created. This operator expands the query subgraph induced by $P_1, P_2, \dots, P_{i - 1}$ by adding both new query vertices and new query edges. The function of this extension operator is to estimate the number of matches of the query subgraph induced by $P_1, P_2, \dots, P_{i - 1}$ that can be extended along $P_i$.

\underline{\emph{Closure check operator.}} If the target $t(P_i)$ appears in some of the preceding paths $P_1, P_2, \dots, P_{i - 1}$, $P_i$ is a cycle-forming path, so a closure check operator is created. The closure check operator does not introduce any new endpoint to the query subgraph induced by $P_1, P_2, \dots, P_{i - 1}$. The function of this operator is to check against an additional connection constraint between two existing query vertices in $P_1, P_2, \dots, P_{i - 1}$.

In Example~\ref{eg:wavsc-example}, the plan is finally composed of an extension operator through $u_1 \to u_2$, an extension operator through $u_2 \to u_3 \to u_4$, and a closure check operator through $u_4 \to u_2$.

\noindent\underline{\textbf{Execution of estimation plan.}}
Let $(o_1, o_2, \dots, o_n)$ be an estimation plan for $\operatorname{card}(Q, G)$, where $o_1, o_2, \dots, o_n$ are the operators created according to the ordered directed paths $P_1, P_2, \dots, P_n$. The operators in the plan are executed sequentially. When all operators have been executed, the estimated cardinality $\hat{\operatorname{card}}(Q, G)$ is obtained. To calculate $\hat{\operatorname{card}}(Q, G)$, some essential information is maintained during execution. For $i = 1, 2, \dots, n$, let $Q[i]$ denote the query subgraph induced by $P_1, P_2, \dots, P_i$. After the operator $o_i$ is executed, \textsc{WavSC} maintains the following information.
\begin{itemize}[leftmargin=1em]
    \item \emph{\underline{Partial query cardinality.}} $\hat{\operatorname{card}}(Q[i], G)$, the estimated number of matches of $Q[i]$;
    \item \emph{\underline{Partial cardinality distribution.}} For each query vertex $u$ in $Q[i]$ that also appears in some succeeding path $P_j$ with $j > i$ (we call it active vertex later), how this estimated number of matches of $Q[i]$ is distributed among the candidate vertex groups of $u$.
\end{itemize}
After executing $o_n$, $\hat{\operatorname{card}}(Q[n], G)$ is returned as $\hat{\operatorname{card}}(Q, G)$ because $Q[n] = Q$. For ease of presentation, define $Q[0]$ as the single source vertex $s(P_1)$ of $P_1$. 

\begin{definition}[Active query vertex]
    A query vertex in $Q[i]$ is active if it also appears in some succeeding path $P_j$ with $j > i$. The set of active query vertices in $Q[i]$ is denoted as $A[i]$.
\end{definition}

\begin{proposition}
    For $i \ge 1$, if a vertex in $Q[i]$ is inactive, it is inactive in all $Q[j]$ for $j > i$.
\end{proposition}

This property ensures that partial cardinality distributions need to be maintained only for the active query vertices in $Q[i]$. In Example~\ref{eg:wavsc-example}, the active vertex in $Q[0]$ is $u_1$; the active vertex in $Q[1]$ is $u_2$; the active vertices in $Q[2]$ are $u_2$ and $u_4$.

\subsection{Execution of Extension Operators}
\label{subsec:extension-operator-execution}

In this subsection, we introduce how to execute an extension operator $o_i$. Let $P_i$ be the path pattern corresponding to $o_i$ with source $s(P_i)$ and target $t(P_i)$. The partial cardinality distributions related to the active vertices in $Q[i]$ are updated based on the partial cardinality distributions related to the active vertices in $Q[i - 1]$.

\noindent\textbf{\underline{Base Case ($\boldsymbol{i = 1}$).}}
When $i = 1$, $o_i$ is the first operator of the plan. The execution of $o_1$ operates on the partial cardinality distributions of $Q[0]$. Note that $Q[0]$ is the single source vertex $s(P_1)$ of $P_1$. The partial cardinality distributions of $Q[0]$ are initialized to be uniformly distributed among all data vertices in the vertex groups that match $s(P_1)$. In particular, for each candidate vertex group $V_j \in \mathcal{V}_{\mathrm{WAV}}$ that matches $s(P_1)$, \textsc{WavSC} records $|V_j|$, the number of matches of $Q[0]$ within $V_j$, and a uniform distribution on $V_j$. In Example~\ref{eg:wavsc-example}, $Q[0]$ is the query vertex $u_1$, and the vertex group $V_D$ matches $u_1$, so all vertices in $V_D$ are candidate matches of $u_1$. \textsc{WavSC} records $|V_D| = 3$ and a uniform distribution on $V_D$.

The extension operator $o_1$ is executed as follows.

\textit{\underline{(1) Estimation of partial query cardinality.}}
\textsc{WavSC} estimates the partial cardinality $\hat{\operatorname{card}}(Q[1],G)$. The estimation utilizes the statistics in the summary related to $P_1$. Let $(V_{\mathrm{src}}, V_{\mathrm{tgt}}, P_1) \in \mathcal{E}_{\mathrm{WAV}}$ be a triple related to $P_1$. The summary must store some statistics related to $(V_{\mathrm{src}}, V_{\mathrm{tgt}}, P_1)$.

\begin{itemize}[leftmargin=1em]
    \item If $R(v, V_{\mathrm{tgt}}, P_1)$ is stored where $v \in V_{\mathrm{src}}$, $|R(v, V_{\mathrm{tgt}}, P_1)|$ matches of $Q[1]$ are obtained by extending from $v$ to a vertex in $R(v, V_{\mathrm{tgt}}, P_1)$ through paths matching $P_1$.
    \item If $\tau_{\mathrm{open}}(S, V_{\mathrm{tgt}}, P_1)$ is stored where $S \subseteq V_{\mathrm{src}}$, $|S| \cdot \tau_{\mathrm{open}}(S, V_{\mathrm{tgt}}, P_1)$ matches of $Q[1]$ are expected to be obtained by extending from a vertex in $S$ to a vertex in $V_{\mathrm{tgt}}$ through paths matching $P_1$.
\end{itemize}
Therefore, the total number of matches of $Q[1]$ obtained by extending from a vertex in $V_{\mathrm{src}}$ to a vertex in $V_{\mathrm{tgt}}$ through paths matching $P_1$ is estimated as
\begin{equation}\label{eqn:base-case}
    \hat{\operatorname{card}}(Q[1], G \mid V_{\mathrm{src}}, V_{\mathrm{tgt}}, P_1) := |S|\cdot\tau_{\mathrm{open}}(S, V_{\mathrm{tgt}}, P_1) + \sum_{\substack{v \in V_{\mathrm{src}}\\R(v, V_{\mathrm{tgt}}, P_1) \in \mathcal{M}_{\mathrm{WAV}}}} \left|R(v, V_{\mathrm{tgt}}, P_1)\right|. 
\end{equation}
Summing $\hat{\operatorname{card}}(Q[1], G \mid V_{\mathrm{src}}, V_{\mathrm{tgt}}, P_1)$ over all triples $(V_{\mathrm{src}}, V_{\mathrm{tgt}}, P_1) \in \mathcal{E}_{\mathrm{WAV}}$ related to $P_1$ yields $\hat{\operatorname{card}}(Q[1], G)$. In Example~\ref{eg:wavsc-example}, $(V_D, V_A, D \to A)$ is the only triple related to the path $P_1 = u_1 \to u_2$ (in pattern $D \to A$), where $V_D = \{d_1, d_2, d_3\}$. The summary stores $R(d_1, V_A, D \to A) = \{a_1, a_2, a_3\}$ and $\tau_{\mathrm{open}}(\{d_2, d_3\}, V_A, D \to A) = 1$. Therefore, $\hat{\operatorname{card}}(Q[1], G) = |R(d_1, V_A, D \to A)| + |\{d_2, d_3\}| \cdot \tau_{\mathrm{open}}(\{d_2, d_3\}, V_A, D \to A) = 3 + 2 \times 1 = 5$.

\textit{\underline{(2) Estimation of partial query cardinality distribution.}}
If $o_1$ is not the last operator, it is easy to prove that either $s(P_1)$ or $t(P_1)$ is active in $Q[1]$. Let $(V_{\mathrm{src}}, V_{\mathrm{tgt}}, P_1) \in \mathcal{E}_{\mathrm{WAV}}$ be a triple related to $P_1$.

\begin{itemize}[leftmargin=1em]
    \item \underline{\emph{Active target vertex $t(P_1)$.}} If $t(P_1)$ is active in $Q[1]$, the $\hat{\operatorname{card}}(Q[1], G \mid V_{\mathrm{src}}, V_{\mathrm{tgt}}, P_1)$ estimated matches of $Q[1]$ obtained by extending from a vertex in $V_{\mathrm{src}}$ to a vertex in $V_{\mathrm{tgt}}$ through paths matching $P_1$ are distributed as follows. For all $v_t \in V_{\mathrm{tgt}}$, the number of such matches of $Q[1]$ in which $t(P_1)$ is matched to $v_t$ is
    \begin{equation*} 
        \sum_{\substack{v \in V_{\mathrm{src}}\\R(v, V_{\mathrm{tgt}}, P_1) \in \mathcal{M}_{\mathrm{WAV}}}} \left|R(v, V_{\mathrm{tgt}}, P_1) \cap \{v_t\}\right| + \frac{|S| \cdot \tau_{\mathrm{open}}(S, V_{\mathrm{tgt}}, P_1)}{|V_{\mathrm{tgt}}|}. 
    \end{equation*}
    \item \underline{\emph{Active source vertex $s(P_1)$.}} If $s(P_1)$ is active in $Q[1]$, for all $v_s \in V_{\mathrm{src}}$, the number of such matches of $Q[1]$ in which $s(P_1)$ is matched to $v_s$ is $|R(v_s, V_{\mathrm{tgt}}, P_1)|$ if $v_s \in V_{\mathrm{src}}$ and $R(v_s, V_{\mathrm{tgt}}, P_1) \in \mathcal{M}_{\mathrm{WAV}}$, and is $\tau_{\mathrm{open}}(S, V_{\mathrm{tgt}}, P_1)$ otherwise, where $S = V_{\mathrm{src}} \setminus \{v \in V_{\mathrm{src}} \mid R(v, V_{\mathrm{tgt}}, P_1) \in \mathcal{M}_{\mathrm{WAV}}\}$.
\end{itemize}

In the following, we denote this distribution as $\pi_u^i(\cdot \mid V)$, where $u$ is an active query vertex in $Q[i]$, and $V$ is a candidate vertex group of $u$.\footnote{The notation is used for clarity. In implementation, data vertices that cannot be distinguished by the available summary statistics can be represented together in a compact form, avoiding the need to maintain a separate value for every vertex.} For all $v \in V$, $\pi_u^i(v \mid V)$ is the estimated number of matches of $Q[i]$ that map $u$ to $v$ conditioned on $u$ being mapped to a vertex in $V$. In Example~\ref{eg:wavsc-example}, $t(P_1) = u_2$ is the only active vertex in $Q[1]$. The only related triple is $(V_D, V_A, D \to A)$, where $V_D = \{d_1, d_2, d_3\}$ and $V_A = \{a_1, a_2, a_3, a_4\}$. We have $\pi_{u_2}^1(a_1 \mid V_A) = \pi_{u_2}^1(a_2 \mid V_A) = \pi_{u_2}^1(a_3 \mid V_A) = 3/2$ and $\pi_{u_2}^1(a_4 \mid V_A) = 1/2$.

\noindent\textbf{\underline{General Case ($\boldsymbol{i > 1}$).}}
\textsc{WavSC} executes an extension operator $o_i$ for $i > 1$ in the same way as presented in the base case for $i = 1$ except that the partial cardinality distributions for $Q[i - 1]$ have already been obtained.

\textit{\underline{(1) Estimation of partial query cardinality.}}
As with the base case, consider a triple $(V_{\mathrm{src}}, V_{\mathrm{tgt}}, P_i) \in \mathcal{E}_{\mathrm{WAV}}$ related to $P_i$, a source data vertex $v_s \in V_{\mathrm{src}}$, and a target data vertex $v_t \in V_{\mathrm{tgt}}$. Let $\phi^i(v_s, v_t, P_i)$ denote the estimated number of extensions that apply to a single match of $Q[i - 1]$ where $s(P_i)$ maps to $v_s$, $t(P_i)$ maps to $v_t$, and the extensions go through paths matching $P_i$. We have
\begin{equation*}
    \phi^i(v_s, v_t, P_i)=
    \begin{cases}
        \left|R(v_s, V_{\mathrm{tgt}}, P_i) \cap \{v_t\}\right| & \text{if } R(v_s, V_{\mathrm{tgt}}, P_i) \in \mathcal{M}_{\mathrm{WAV}},\\
        \dfrac{\tau_{\mathrm{open}}(S, V_{\mathrm{tgt}}, P_i)}{|V_{\mathrm{tgt}}|} & \text{otherwise},
    \end{cases}
\end{equation*}
where $S = V_{\mathrm{src}} \setminus \{v \in V_{\mathrm{src}} \mid R(v, V_{\mathrm{tgt}}, P_i) \in \mathcal{M}_{\mathrm{WAV}}\}$.

For this triple $(V_{\mathrm{src}}, V_{\mathrm{tgt}}, P_i)$, there are $\pi_{s(P_i)}^{i - 1}(v_s \mid V_{\mathrm{src}})$ matches of $Q[i - 1]$ that map $s(P_i)$ to $v_s$. Based on these matches, the extensions through $P_i$ produce $\pi_{s(P_i)}^{i - 1}(v_s \mid V_{\mathrm{src}}) \phi^i(v_s, v_t, P_i)$ matches of $Q[i]$ in which $t(P_i)$ maps to $v_t$. Therefore,
\begin{equation*}
    \hat{\operatorname{card}}(Q[i], G \mid V_{\mathrm{src}}, V_{\mathrm{tgt}}, P_i) = \sum_{v_s \in V_{\mathrm{src}}} \pi_{s(P_i)}^{i - 1}(v_s \mid V_{\mathrm{src}}) \sum_{v_t \in V_{\mathrm{tgt}}} \phi^i(v_s, v_t, P_i).
\end{equation*}
Not surprisingly, Eq.~\eqref{eqn:base-case} is consistent with this equation as $\pi_{s(P_1)}^0 (v_s \mid V_{\mathrm{src}}) = 1$ for all $v_s \in V_{\mathrm{src}}$.

Finally, summing $\hat{\operatorname{card}}(Q[i], G \mid V_{\mathrm{src}}, V_{\mathrm{tgt}}, P_i)$ over all triples $(V_{\mathrm{src}}, V_{\mathrm{tgt}}, P_i)$ related to $P_i$ yields
\begin{equation*}
    \hat{\operatorname{card}}(Q[i], G) = \sum_{(V_{\mathrm{src}}, V_{\mathrm{tgt}}, P_i) \in \mathcal{E}_{\mathrm{WAV}}} \hat{\operatorname{card}}(Q[i], G \mid V_{\mathrm{src}}, V_{\mathrm{tgt}}, P_i).
\end{equation*}

In Example~\ref{eg:wavsc-example}, consider the extension operator through path $P_2 = u_2 \to u_3 \to u_4$. In the summary, the only triple related to $P_2$ is $(V_A, V_C, A \to B \to C)$, and $\tau_{\mathrm{open}}(V_A, V_C, A \to B \to C) = 7/4$ indicates that each match of $Q[1]$ produces $7/4$ extensions on average. Since $\hat{\operatorname{card}}(Q[1], G) = 5$, this extension gives $\hat{\operatorname{card}}(Q[2],G) = 5 \times 7/4 = 35/4$.

\textit{\underline{(2) Estimation of partial query cardinality distribution.}}
Let $u$ be an active vertex in $Q[i]$. Its partial cardinality distribution is updated according to its position in $P_i$.

\begin{itemize}[leftmargin=1em]
    \item \underline{\emph{Active target vertex $t(P_i)$.}} If $t(P_i)$ is active in $Q[i]$, its partial cardinality distribution is calculated directly based on the extensions produced by $o_i$. For each candidate vertex group $V_{\mathrm{tgt}}$ of $t(P_i)$ and each vertex $v_t \in V_{\mathrm{tgt}}$, the estimated number of matches of $Q[i]$ that map $t(P_i)$ to $v_t$ is
    \begin{equation*}
        \pi_{t(P_i)}^i(v_t \mid V_{\mathrm{tgt}}) = \sum_{(V_{\mathrm{src}}, V_{\mathrm{tgt}}, P_i) \in \mathcal{E}_{\mathrm{WAV}}} \sum_{v_s \in V_{\mathrm{src}}} \pi_{s(P_i)}^{i - 1}(v_s \mid V_{\mathrm{src}}) \phi^i(v_s, v_t, P_i).
    \end{equation*}
    \item \underline{\emph{Active source vertex $s(P_i)$.}} If $s(P_i)$ remains active in $Q[i]$, its previous distribution is updated according to the number of extensions produced from each source vertex. For each candidate vertex group $V_{\mathrm{src}}$ of $s(P_i)$ and each vertex $v_s \in V_{\mathrm{src}}$, the updated distribution is
    \begin{equation*}
        \pi_{s(P_i)}^i(v_s \mid V_{\mathrm{src}}) = \pi_{s(P_i)}^{i - 1}(v_s \mid V_{\mathrm{src}}) \sum_{(V_{\mathrm{src}}, V_{\mathrm{tgt}}, P_i) \in \mathcal{E}_{\mathrm{WAV}}} \sum_{v_t \in V_{\mathrm{tgt}}} \phi^i(v_s, v_t, P_i).
    \end{equation*}
    \item \underline{\emph{Other active vertices.}} For any active vertex $u \in A[i] \setminus \{s(P_i), t(P_i)\}$, the operator $o_i$ provides no additional information about how its matches are distributed among its candidate data vertices. Therefore, \textsc{WavSC} preserves its relative distribution and scales the maintained counts by the ratio between the new and previous partial query cardinalities. For each candidate vertex group $V$ of $u$ and each vertex $v \in V$, the updated distribution is
    \begin{equation*}
        \pi_u^i(v \mid V) = \pi_u^{i - 1}(v \mid V) \frac{\hat{\operatorname{card}}(Q[i], G)}{\hat{\operatorname{card}}(Q[i - 1], G)}.
    \end{equation*}
    This update avoids propagating the extension through every active vertex while keeping the maintained counts consistent with the new partial query cardinality.
\end{itemize}

In Example~\ref{eg:wavsc-example}, $u_2$ and $u_4$ are the active query vertices in $Q[2]$, and $u_2$ and $u_4$ are the source and target of $u_2 \to u_3 \to u_4$, respectively. The only candidate vertex group of $u_2$ is $V_A = \{a_1, a_2, a_3, a_4\}$. Since $\phi^2(a_i, c_j, P_2)=\frac{7}{12}$ for every $a_i \in V_A$ and $c_j \in V_C$, we have $\pi_{u_2}^2(a_1 \mid V_A) = \frac{3}{2} \times 3 \times \frac{7}{12} = \frac{21}{8}$, $\pi_{u_2}^2(a_2 \mid V_A) = \frac{21}{8}$, $\pi_{u_2}^2(a_3 \mid V_A) = \frac{21}{8}$, and $\pi_{u_2}^2(a_4 \mid V_A) = \frac{7}{8}$. The only candidate vertex group of $u_4$ is $V_C = \{c_1, c_2, c_3\}$. We have $\pi_{u_4}^2(c_1 \mid V_C) = \left(\frac{3}{2} + \frac{3}{2} + \frac{3}{2} + \frac{1}{2}\right) \times \frac{7}{12} = \frac{35}{12}$, $\pi_{u_4}^2(c_2 \mid V_C) = \frac{35}{12}$, and $\pi_{u_4}^2(c_3 \mid V_C) = \frac{35}{12}$.

\subsection{Execution of Closure Check Operators}
\label{subsec:closure-check-operator-execution}

Unlike extension operators, any closure check operator is not executed independently. Its execution depends on its closest preceding extension operator. Suppose that an extension operator $o_i$ is immediately followed by closure check operators $o_{i + 1}, o_{i + 2}, \dots, o_j$. Each of $o_{i + 1}, \dots, o_j$ is executed to update the information maintained for $Q[i - 1]$. When all of $o_{i + 1}, \dots, o_j$ have been executed, \textsc{WavSC} produces the partial query cardinality and partial cardinality distributions for $Q[j]$.

\underline{\textit{(1) Estimation of partial query cardinality.}}
After the extension operator $o_i$ has been executed, $\phi^i(v_s, v_t, P_i)$ has been obtained for all extensions from $v_s$ to $v_t$ through $P_i$ that apply to the matches of $Q[i]$. The closure check operators $o_{i + 1}, o_{i + 2}, \dots, o_j$ calibrate $\phi^i(v_s, v_t, P_i)$ because invalid extensions must be filtered out. Without loss of generality, we only introduce how to execute $o_{i + 1}$ because $o_{i + 2}, \dots, o_j$ are executed in the same way as $o_{i + 1}$.

\underline{\textit{Case~1.}}
In this case, $o_{i + 1}$ checks if $s(P_i)$ is adjacent to $t(P_i)$ in $Q$, and $\tau_{\mathrm{close}}(V_{\mathrm{src}}, V_{\mathrm{tgt}}, P_i)$ is stored in the summary for the triple $(V_{\mathrm{src}}, V_{\mathrm{tgt}}, P_i)$. The ratio $\tau_{\mathrm{close}}(V_{\mathrm{src}}, V_{\mathrm{tgt}}, P_i) / \tau_{\mathrm{open}}(V_{\mathrm{src}}, V_{\mathrm{tgt}}, P_i)$ estimates the fraction of extensions from $v_s$ to $v_t$ through $P_i$ that pass the closure check $o_{i + 1}$. Therefore, $\phi^i(v_s, v_t, P_i)$ is updated to $\phi^i(v_s, v_t, P_i) \tau_{\mathrm{close}}(V_{\mathrm{src}}, V_{\mathrm{tgt}}, P_i) / \tau_{\mathrm{open}}(V_{\mathrm{src}}, V_{\mathrm{tgt}}, P_i)$.

\underline{\textit{Case~2.}}
In this case, $o_{i + 1}$ checks if $s(P_i)$ or $t(P_i)$ is adjacent to another active query vertex in $Q[i]$, and no statistic $\tau_{\mathrm{close}}(V_{\mathrm{src}}, V_{\mathrm{tgt}}, P_i)$ in the summary is related to this closure check. We use the sampling-based method proposed in \textsc{Color}~\cite{COLOR:DBLP:journals/pvldb/DeedsSKS24} to estimate the closure probability $\alpha$ by the fraction of sampled paths that pass the closure check $o_{i + 1}$. Therefore, $\phi^i(v_s, v_t, P_i)$ is updated to $\alpha \cdot \phi^i(v_s, v_t, P_i)$.

\underline{\textit{Case~3.}}
In this case, $o_{i + 1}$ checks if an internal vertex $x$ of $P_i$ is adjacent to another active query vertex in $Q[i]$. Since $x$ can map to different candidate vertex groups, the closure probability depends on the candidate vertex group matched by $x$. For each candidate vertex group $V_m$ of $x$, let $\alpha_m$ be the closure probability calculated as in Case~2, and let $w_m$ be the estimated number of extensions counted by $\phi^i(v_s, v_t, P_i)$ in which $x$ is matched to a vertex in $V_m$. We calculate the weighted closure probability as $\widetilde{\alpha} = \frac{\sum_{V_m} w_m \alpha_m}{\sum_{V_m} w_m}.$ Therefore, $\phi^i(v_s, v_t, P_i)$ is updated to $\widetilde{\alpha} \cdot \phi^i(v_s, v_t, P_i)$.

After executing all closure check operators $o_{i + 1}, o_{i + 2}, \dots, o_j$ following the extension operator $o_i$, $\phi^i(v_s, v_t, P_i)$ is finally updated to the estimated number of extensions from $v_s$ to $v_t$ through paths matching $P_i$ that apply to a single match of $Q[i - 1]$ and also pass all closure checks $o_{i + 1}, o_{i + 2}, \dots, o_j$. Therefore,
\begin{equation*}
    \hat{\operatorname{card}}(Q[j], G) = \sum_{(V_{\mathrm{src}}, V_{\mathrm{tgt}}, P_i) \in \mathcal{E}_{\mathrm{WAV}}} \sum_{v_s \in V_{\mathrm{src}}} \pi_{s(P_i)}^{i - 1}(v_s \mid V_{\mathrm{src}}) \sum_{v_t \in V_{\mathrm{tgt}}} \phi^i(v_s, v_t, P_i).
\end{equation*}

\textit{\underline{(2) Estimation of partial query cardinality distribution.}}
\textsc{WavSC} estimates the partial cardinality distributions for every active query vertex in $Q[j]$ in the same way as described in Section~\ref{subsec:extension-operator-execution}.

In Example~\ref{eg:wavsc-example}, consider the closure check operator through path $P_3 = u_4 \to u_2$. Since $\tau_{\mathrm{close}}(V_A, V_C, A \to B \to C) = 1$ and $\tau_{\mathrm{open}}(V_A, V_C, A \to B \to C) = \frac{7}{4}$ are stored, this closure check retains a fraction $\frac{4}{7}$ of the estimated matches of $Q[2]$. Therefore, we update $\pi_{u_2}^3(a_1 \mid V_A) = \frac{4}{7} \times \frac{21}{8} = \frac{3}{2}$, $\pi_{u_2}^3(a_2 \mid V_A) = \frac{3}{2}$, $\pi_{u_2}^3(a_3 \mid V_A) = \frac{3}{2}$, and $\pi_{u_2}^3(a_4 \mid V_A) = \frac{1}{2}$. The only candidate vertex group of $u_4$ is $V_C = \{c_1, c_2, c_3\}$. We have $\pi_{u_4}^3(c_1 \mid V_C) = \frac{4}{7} \times \frac{35}{12} = \frac{5}{3}$, $\pi_{u_4}^3(c_2 \mid V_C) = \frac{5}{3}$, and $\pi_{u_4}^3(c_3 \mid V_C) = \frac{5}{3}$. This closure check multiplies every $\phi^2(v_s, v_t, P_2)$ by $\frac{4}{7}$. Since all other terms in the cardinality formula remain unchanged, $\hat{\operatorname{card}}(Q[3], G) = \frac{4}{7} \hat{\operatorname{card}}(Q[2], G) = \frac{4}{7} \times \frac{35}{4} = 5$.

\subsection{Time Complexity}
\label{subsec:estimation-complexity}

We analyze the time complexity in Appendix~\ref{apx:complexity-estimation}. Given the query graph $Q$ and the WAV summary $\mathcal{S}_{\text{WAV}}$, \textsc{WavSC} estimates $\operatorname{card}(Q, G)$ in $O(|E_Q| \cdot |V_Q| \cdot |\mathcal{M}_{\mathrm{WAV}}|)$ time, which depends only on the size of $Q$ and $\mathcal{S}_{\text{WAV}}$. \textsc{WavSC} does not access $G$. In contrast, \textsc{FaSTest}~\cite{FaSTest:DBLP:journals/pvldb/ShinSPH24} and sampling-based methods access $G$ for every query.

\subsection{Generation of Estimation Plan}
\label{subsec:plan-generation}

This subsection introduces how to generate a good estimation plan that reduces the online cost of subgraph counting while maintaining high estimation accuracy. As introduced in Section~\ref{subsec:estimation-plans}, the key to generating a plan is the order and orientation of the paths in the decomposition of the query $Q$. Starting from an empty plan, \textsc{WavSC} repeatedly adds a directed extension path $P$ to the plan, followed by all closure check paths enabled by $P$ until all edges in $Q$ are covered by the plan. The objective is to minimize the total number of active vertices in $Q[1], Q[2], \dots, Q[n]$ because each active query vertex requires a partial cardinality distribution to be maintained for use by the succeeding operators. Keeping fewer distributions saves more cost in online estimation.

Since it is NP-hard to find the optimal plan, a greedy heuristic is proposed. Following the min-width principle~\cite{FAQ:DBLP:conf/pods/KhamisNR16, EmptyHeaded:DBLP:conf/sigmod/AbergerTOR16, MinWidth:DBLP:journals/jacm/Freuder82}, \textsc{WavSC} greedily selects the directed extension path that minimizes the number of active query vertices remaining after adding itself and all related closure checks to the plan. If many candidate extension paths result in the minimum number of active vertices, \textsc{WavSC} prefers multi-hop paths. Among all candidates of the same type, \textsc{WavSC} prefers the one with more associated multisets $R$ stored in the summary.

\section{Experimental Evaluation}
\label{sec:experiments}

\subsection{Experimental Setting}

\noindent\underline{\textbf{Baselines.}}
We compared \textsc{WavSC} with the following methods. Their available open-source implementations were used in the evaluation.
\begin{itemize}[leftmargin=1em]
    \item \textit{Summary-based methods \textsc{Color}~\cite{COLOR:DBLP:journals/pvldb/DeedsSKS24} and \textsc{PathCE}~\cite{PathCE:DBLP:journals/pvldb/WangYL25}.} They are chosen because they report better performance than previous summary-based methods such as \textsc{C-Set}~\cite{C-Set:DBLP:conf/icde/NeumannM11}, \textsc{SumRDF}~\cite{SumRDF:DBLP:conf/www/StefanoniMK18}, CEG~\cite{CEG:DBLP:journals/pvldb/ChenHWSS22}, and \textsc{FactorJoin}~\cite{FactorJoin:DBLP:journals/pacmmod/WuNAKM23}.
    \item \textit{Sampling-based method \textsc{FaSTest}~\cite{FaSTest:DBLP:journals/pvldb/ShinSPH24} with two variants \textsc{FaSTest-online} and \textsc{FaSTest-indexed}.} It is selected because it reports better performance than \textsc{Alley}~\cite{Alley:DBLP:conf/sigmod/KimKFH21}.
    \item \textit{Learning-based method \textsc{FlowSC}~\cite{FLOWSC:DBLP:journals/pvldb/GuoYZWZL25}.} It is selected because it reports better performance than existing end-to-end learning-based methods such as \textsc{NeurSC}~\cite{NeurSC:DBLP:conf/sigmod/WangH000022} and \textsc{LearnSC}~\cite{LearnSC:DBLP:conf/icde/HouZT24}.
\end{itemize}

\noindent\underline{\textbf{Environment.}}
\textsc{WavSC} was implemented in C++17. All methods were evaluated on a server with two \qty{2.10}{GHz} Intel Xeon Gold 5218R CPUs, \qty{754}{GiB} RAM, and Ubuntu 22.04.5 LTS. \textsc{WavSC} builds the WAV summary with up to 16 threads, and all methods estimate each query with a single thread.\footnote{Only the enumeration and counting of patterns run in parallel. For fairness, the baselines that support parallel construction, such as \textsc{PathCE}, also use multiple threads.}

\noindent\underline{\textbf{Datasets.}}
We used five real-world graph datasets: Yeast, DBLP, Youtube, and Patents, with their query workloads~\cite{InMemSM:DBLP:conf/sigmod/Sun020}, and the IMDB workload from the Join Order Benchmark (JOB)~\cite{JOB:DBLP:journals/vldb/LeisRGMBKN18}. Following \textsc{PathCE}~\cite{PathCE:DBLP:journals/pvldb/WangYL25}, we converted IMDB into a labeled graph dataset and the JOB queries into graph queries. Table~\ref{tab:datasets} reports the statistics of the datasets.

\begin{table}[t]
    \centering
    \caption{Statistics of datasets. $|\Sigma_V|$ and $|\Sigma_E|$ denote the
    numbers of vertex and edge labels, respectively; $|Q|$ is the number of
    queries with available ground-truth cardinalities.}
    \label{tab:datasets}
    \begin{tabular}{@{}lrrrrr@{}}
        \toprule
        Dataset & $|V|$ & $|E|$ & $|\Sigma_V|$ & $|\Sigma_E|$ & $|Q|$ \\
        \midrule
        Yeast   & 3.1K  & 12.5K  & 71 & 1  & \num{1722} \\
        DBLP    & 317K  & 1.05M  & 15 & 1  & \num{600} \\
        Youtube & 1.13M & 2.99M  & 25 & 1  & \num{862} \\
        Patents & 3.77M & 16.5M  & 20 & 1  & \num{1366} \\
        IMDB & 52.6M & 119M   & 13 & 13 & \num{35} \\
        \bottomrule
    \end{tabular}
\end{table}

\noindent\underline{\textbf{Query workloads.}}
For each dataset, the query workload is randomly divided into two equally sized disjoint subsets of queries. One is used for offline summary construction or model training, and the other is used for online subgraph counting. Each reported result is the average over four such random splits.

\noindent\underline{\textbf{Parameter setting.}}
In all experiments, the WAV summaries only use edge patterns and length-2 path patterns. Longer paths are not used because their candidate space grows quickly, their reuse across evaluation queries becomes weaker, and the resulting statistics are more likely to become query-specific.

The storage budget on a WAV summary is set relative to the size $B_0$ of a simple WAV summary in which only edge patterns are used and no multiset-form statistics are used. We set the storage budget $B = (1 + \alpha) B_0$ and use $\alpha B_0$ space to store multi-hop path patterns and multiset-form statistics. Unless otherwise stated, we set $\alpha = 0.2$ for Yeast, $\alpha = 1.0$ for DBLP and Youtube, $\alpha = 0.1$ for Patents, and $\alpha = 0.05$ for IMDB. A larger $\alpha$ improves the accuracy with diminishing gains and a growing latency (Figure~\ref{fig:exp-budget}). On a new dataset, $\alpha$ can be tuned on the construction workload alone, by increasing it from 0 until the accuracy on held-out construction queries stops improving or the summary reaches the available storage.

\noindent\underline{\textbf{Performance metrics.}}
All methods were evaluated in terms of accuracy and efficiency. The accuracy is measured by q-error~\cite{QError:DBLP:journals/pvldb/MoerkotteNS09}, the standard accuracy metric in ASC benchmarks~\cite{G-CARE:DBLP:conf/sigmod/ParkKBKHH20}. For a query $Q$, the q-error is evaluated by $\max\left\{\frac{\hat{\operatorname{card}}(Q, G)}{\operatorname{card}(Q, G)}, \frac{\operatorname{card}(Q, G)}{\hat{\operatorname{card}}(Q, G)}\right\}$. Given a query workload, the accuracy of a method is measured by the following metrics:
\begin{itemize}[leftmargin=1em]
    \item \emph{Median-QE}: the median of the q-errors for all queries. It is robust to a small number of extremely hard outliers.
    \item \emph{GMQE}: the geometric mean of the q-errors for all queries.  It summarizes overall performance on the multiplicative q-error scale while avoiding the domination of the arithmetic mean by a few very large errors.
    \item \emph{P90/P95-QE}: the 90th/95th-percentile of the q-errors for all queries. They represent the tail behavior of the method.
\end{itemize}

The efficiency is measured by online estimation latency, offline build time (summary construction, model training, or preprocessing), and the size of persistent indexes exposed by the baseline.

\subsection{Experimental Results}

\noindent\underline{\textbf{Accuracy.}}
Table~\ref{tab:exp-accuracy} reports the results of accuracy evaluation.

\begin{table}[t]
    \centering
    \caption{Accuracy evaluation results (lower is better). \best{Bold} marks the best result among all methods, \bestsum{underline} marks the best result among all summary-based methods, and N/A indicates an unfinished run.}
    \label{tab:exp-accuracy}
    \begin{tabular}{@{}llrrrrr@{}}
        \toprule
         & & \multicolumn{3}{c}{Summary-based} & Sampling-based & Learning-based \\
        \cmidrule(lr){3-5}\cmidrule(lr){6-6}\cmidrule(l){7-7}
        Dataset & Metric & \textsc{Color} & \textsc{PathCE} & \textsc{WavSC} & \textsc{FaSTest} & \textsc{FlowSC} \\
        \midrule
        \multirow{4}{*}{Yeast}
         & Median-QE & 25.5 & $1.1 \times 10^{6}$ & \bestsum{6.82} & \best{1.03} & 29.6 \\
         & GMQE      & 111.2 & $5.3 \times 10^{6}$ & \bestsum{22.0} & \best{1.06} & 80.7 \\
         & P90-QE    & $5.5 \times 10^{4}$ & $2.2 \times 10^{13}$ & \bestsum{$2.0 \times 10^{3}$} & \best{1.13} & $1.1 \times 10^{4}$ \\
         & P95-QE    & $2.3 \times 10^{6}$ & $1.8 \times 10^{15}$ & \bestsum{$2.4 \times 10^{4}$} & \best{1.18} & $2.1 \times 10^{5}$ \\
        \midrule
        \multirow{4}{*}{DBLP}
         & Median-QE & 1.36 & \multirow{4}{*}{N/A} & \bestsum{1.13} & \best{1.01} & 1.51 \\
         & GMQE      & 1.53 &  & \bestsum{1.18} & \best{1.01} & 1.80 \\
         & P90-QE    & 2.53 &  & \bestsum{1.43} & \best{1.03} & 3.48 \\
         & P95-QE    & 3.21 &  & \bestsum{1.60} & \best{1.04} & 4.84 \\
        \midrule
        \multirow{4}{*}{Youtube}
         & Median-QE & 4.66 & \multirow{4}{*}{N/A} & \bestsum{4.01} & \best{1.03} & 4.36 \\
         & GMQE      & 20.8 &  & \bestsum{8.61} & \best{1.06} & 10.4 \\
         & P90-QE    & $4.5 \times 10^{3}$ &  & \bestsum{257.8} & \best{1.16} & 255.4 \\
         & P95-QE    & $1.4 \times 10^{5}$ &  & \bestsum{$1.2 \times 10^{3}$} & \best{1.20} & $4.0 \times 10^{3}$ \\
        \midrule
        \multirow{4}{*}{Patents}
         & Median-QE & 33.2 & \multirow{4}{*}{N/A} & \bestsum{10.6} & \best{1.03} & 5.49 \\
         & GMQE      & 363.4 &  & \bestsum{73.5} & \best{1.05} & 18.6 \\
         & P90-QE    & $3.8 \times 10^{6}$ &  & \bestsum{$1.9 \times 10^{5}$} & \best{1.14} & $2.2 \times 10^{3}$ \\
         & P95-QE    & $3.8 \times 10^{8}$ &  & \bestsum{$4.6 \times 10^{6}$} & \best{1.19} & $2.1 \times 10^{4}$ \\
        \midrule
        \multirow{4}{*}{IMDB}
         & Median-QE & 155.8 & 3.31 & \best{1.20} & \multirow{4}{*}{N/A} & \multirow{4}{*}{N/A} \\
         & GMQE      & 193.2 & 3.58 & \best{1.29} &  &  \\
         & P90-QE    & $8.5 \times 10^{3}$ & 21.1 & \best{1.91} &  &  \\
         & P95-QE    & $3.1 \times 10^{4}$ & 39.0 & \best{3.68} &  &  \\
        \bottomrule
    \end{tabular}
\end{table}

(1) In general, \textsc{WavSC} is the strongest summary-based method. Compared with \textsc{Color}, \textsc{WavSC} improves Median-QE, GMQE, and P90/P95-QE on all five datasets. Gains are the largest on Yeast, Patents, and IMDB because \textsc{Color}'s coarse aggregates miss query structures.

\textsc{PathCE} does not finish on DBLP, Youtube, and Patents. On Yeast, \textsc{WavSC} is much more accurate than \textsc{PathCE} because \textsc{PathCE} drops cycle constraints when deriving upper bounds. \textsc{WavSC} also improves Median-QE, GMQE, and P90/P95-QE on IMDB.

(2) \textsc{WavSC} outperforms the learning-based method \textsc{FlowSC} on Yeast, DBLP, and Youtube, especially in P95-QE. \textsc{FlowSC} is better than \textsc{WavSC} on Patents, where the query cardinalities are easy for \textsc{FlowSC} to learn. However, \textsc{FlowSC} does not finish on IMDB, the largest dataset. 

(3) \textsc{FaSTest} is the most accurate method when its candidate space structure is successfully constructed online. It is more accurate than \textsc{WavSC} on Yeast, DBLP, Youtube, and Patents, and the gap in the tail q-errors is the largest on Patents. Unfortunately, its construction fails on IMDB, the largest dataset. \textsc{WavSC} instead trades accuracy for a reusable, budget-controlled summary.

\begin{figure}[t]
    \centering
    \includegraphics[width=\linewidth]{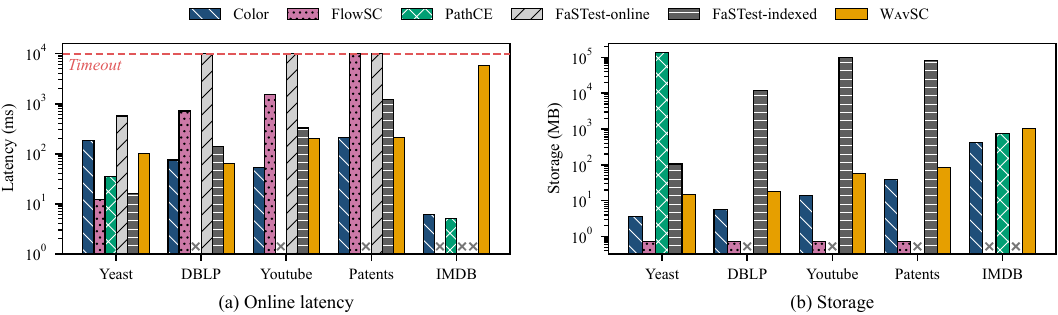}
    \caption{Online latency and storage. Symbol $\times$ indicates failure of summary construction.}
    \label{fig:exp-online-latency}
\end{figure}

\noindent\underline{\textbf{Online Estimation Latency.}}
Figure~\ref{fig:exp-online-latency} reports (a) the average online estimation latency for a query and (b) the storage of each method. 

(1) The latency of \textsc{WavSC} is below \qty{1}{s} on Yeast, DBLP, Youtube, and Patents and \qty{5.8}{s} on IMDB, even though \textsc{WavSC} reads selected path statistics and partial cardinality distributions online.

(2) \textsc{Color} is less accurate than \textsc{WavSC}. It is faster than \textsc{WavSC} only on Youtube and IMDB. On these two datasets, \textsc{WavSC} spends more time to process more statistics in the summary to improve the accuracy of online estimation.

(3) The latency of \textsc{PathCE} is very unstable. It is faster than \textsc{WavSC} if it can finish (on Yeast and IMDB). However, it cannot finish on DBLP, Youtube, and Patents. The latency of \textsc{PathCE} is also very unpredictable as it can finish on the smallest dataset Yeast and the largest dataset IMDB but fails on other datasets.

(4) The latency of \textsc{FlowSC} is also very unstable. It is only faster than \textsc{WavSC} on Yeast but is much slower than \textsc{WavSC} on DBLP and Youtube, times out on Patents, and cannot finish offline model training on IMDB.

(5) \textsc{FaSTest} is slower than \textsc{WavSC} on DBLP, Youtube, and Patents. Without indexing, it often times out ($>$\qty{10}{s}) because candidate-space evidence must be derived online. With indexing, its latency becomes competitive and is lower than that of \textsc{WavSC} on Yeast, but the cost moves to persistent storage. The index stores concrete neighborhood evidence for triangle and four-cycle safety tests, so the comparison must also include build time and persistent storage.

In summary, only \textsc{WavSC} and \textsc{Color} finish online estimation on all five datasets. Although \textsc{WavSC} reads more statistics than \textsc{Color} during online estimation, its latency stays within the \qty{10}{s} limit on every dataset. 

\begin{figure}[t]
    \centering
    \includegraphics[width=0.5\linewidth]{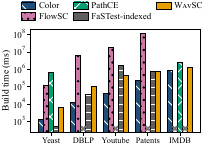}
    \caption{Build time.}
    \label{fig:exp-cost-space}
\end{figure}

\noindent\underline{\textbf{Offline Costs.}}
Figure~\ref{fig:exp-cost-space} shows the build time, and Figure~\ref{fig:exp-online-latency}(b) shows the storage.

(1) Similar to its low latency, \textsc{Color} also constructs summaries faster than \textsc{WavSC} on all datasets. This is because \textsc{WavSC} does more offline work, including enumerating query paths, scoring optional objects, and materializing selected statistics. In addition, \textsc{Color}'s summary is smaller than the WAV summary for each dataset. 

(2) \textsc{PathCE} constructs summaries more slowly than \textsc{WavSC} on Yeast and IMDB, and fails to construct summaries on DBLP, Youtube, and Patents. Its offline behavior is also less predictable.

(3) \textsc{FlowSC} is the slowest to construct summaries on DBLP, Youtube, and Patents due to the high cost of training ML models. Since \textsc{FlowSC} does not build an index, Figure~\ref{fig:exp-online-latency}(b) reports the size of its trained models. It fails to construct the summary on IMDB, the largest dataset.

(4) Since \textsc{FaSTest-online} often times out in online estimation, we only test \textsc{FaSTest-indexed}. \textsc{FaSTest-indexed} stores very large data-dependent indexes, reaching \qty{11.9}{GB} on DBLP, \qty{97.6}{GB} on Youtube, and \qty{83.4}{GB} on Patents, and exhausting memory on IMDB. The WAV summaries are bounded by specified storage budgets.

In summary, \textsc{WavSC} strikes a balance among accuracy, latency, and offline costs. \textsc{FaSTest-indexed} is preferable when memory can hold its index and accuracy matters most, and it is also faster on small data graphs such as Yeast. \textsc{WavSC} is preferable when memory is limited or a lower latency is needed on large data graphs.

\noindent\underline{\textbf{Effects of Components.}}
We study the effects of two main components of \textsc{WavSC} on all five datasets: multi-hop path statistics and stepwise distribution updates. Table~\ref{tab:exp-ablation} reports the accuracy and online latency of \textsc{WavSC} when each component is disabled, with $\alpha$ set to the default value for each dataset. All three configurations are built under the same storage budget $B$ and use as much storage as possible.

\begin{table}[t]
    \centering
    \caption{Effects of components (lower is better). \textbf{Bold} marks the most accurate result, and gray marks a run that exceeds the 10\,s latency limit.}
    \label{tab:exp-ablation}
    \resizebox{\linewidth}{!}{
        \begin{tabular}{@{}llrrrrr@{}}
            \toprule
            Dataset & Configuration & Median-QE & GMQE & P90-QE & P95-QE & Latency (s) \\
            \midrule
            \multirow{3}{*}{\begin{tabular}[c]{@{}l@{}}Yeast\end{tabular}} & Full \textsc{WavSC} & \textbf{6.817} & \textbf{22.039} & {\boldmath $2.030 \times 10^{3}$} & $2.382 \times 10^{4}$ & 0.103 \\
             & \textsc{WavSC} w/o path patterns & 7.621 & 23.186 & $2.125 \times 10^{3}$ & {\boldmath $2.235 \times 10^{4}$} & 0.036 \\
             & \textsc{WavSC} w/o distribution updates & 8.561 & 25.060 & $2.692\times 10^{3}$ & $2.705 \times 10^{4}$ & 0.145 \\
            \midrule
            \multirow{3}{*}{\begin{tabular}[c]{@{}l@{}}DBLP\end{tabular}} & Full \textsc{WavSC} & \textbf{1.133} & \textbf{1.183} & \textbf{1.433} & \textbf{1.601} & 0.063 \\
             & \textsc{WavSC} w/o path patterns & 1.138 & 1.189 & 1.448 & 1.617 & 0.058 \\
             & \textsc{WavSC} w/o distribution updates & 1.481 & 1.814 & 3.892 & 6.971 & 0.120 \\
            \midrule
            \multirow{3}{*}{\begin{tabular}[c]{@{}l@{}}Youtube\end{tabular}} & Full \textsc{WavSC} & \textbf{4.011} & \textbf{8.607} & \textbf{257.833} & {\boldmath $1.208 \times 10^{3}$} & 0.199 \\
             & \textsc{WavSC} w/o path patterns & 4.179 & 8.757 & 314.247 & $1.360 \times 10^{3}$ & 0.181 \\
             & \textsc{WavSC} w/o distribution updates & 7.242 & 15.434 & 929.356 & $5.763 \times 10^{3}$ & 0.276 \\
            \midrule
            \multirow{3}{*}{\begin{tabular}[c]{@{}l@{}}Patents\end{tabular}} & Full \textsc{WavSC} & \textbf{10.561} & \textbf{73.546} & $1.912 \times 10^{5}$ & {\boldmath $4.640 \times 10^{6}$} & 0.211 \\
             & \textsc{WavSC} w/o path patterns & 11.093 & 78.355 & {\boldmath $1.739 \times 10^{5}$} & $5.240 \times 10^{6}$ & 0.206 \\
             & \textsc{WavSC} w/o distribution updates & 15.136 & 119.123 & $4.444 \times 10^{5}$ & $1.651 \times 10^{7}$ & 0.327 \\
            \midrule
            \multirow{3}{*}{\begin{tabular}[c]{@{}l@{}}IMDB\end{tabular}} & Full \textsc{WavSC} & \textbf{1.199} & \textbf{1.287} & \textbf{1.913} & \textbf{3.675} & 5.776 \\
             & \textsc{WavSC} w/o path patterns & 1.202 & 1.291 & 1.936 & 3.684 & 5.786 \\
             & \textcolor{gray}{\textsc{WavSC} w/o distribution updates} & \textcolor{gray}{1.050} & \textcolor{gray}{1.088} & \textcolor{gray}{1.162} & \textcolor{gray}{1.896} & \textcolor{gray}{24.243} \\
            \bottomrule
        \end{tabular}
    }
\end{table}

(1) When multi-hop path statistics are disabled, the Median-QE and GMQE of \textsc{WavSC} increase. This verifies that multi-hop path statistics can improve the accuracy of \textsc{WavSC}. The tail q-errors also increase, except P95-QE on Yeast and P90-QE on Patents. For a few queries, the aggregated statistics of a path pattern can be less accurate than combining those of its edges.

(2) When the stepwise updates of partial cardinality distributions are disabled, a count-based approximation is used instead, which uses only the number of matching endpoints and does not track how the estimated matches are distributed over those endpoints. The Median-QE, GMQE, and tail q-errors of \textsc{WavSC} increase on Yeast, DBLP, Youtube, and Patents. This is because stepwise distribution updates preserve where the estimated matches are located for subsequent extensions, which is essential for \textsc{WavSC}. On IMDB, this configuration is more accurate because it stores only a count instead of the multiset $R(u, V_j, P)$ for each materialized vertex and thus materializes more vertices within the storage budget $B$. However, it exceeds the \qty{10}{s} latency limit and is excluded.

\begin{figure}[t]
    \centering
    \includegraphics[width=0.6\linewidth]{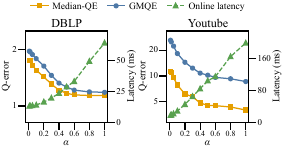}
    \caption{Effects of storage budget.}
    \label{fig:exp-budget}
\end{figure}

\noindent\underline{\textbf{Effects of Storage Budget.}}
We study how the storage budget $B$ on the WAV summary affects the accuracy and latency of \textsc{WavSC}. As introduced in the experimental setting, $B = (1 + \alpha) B_0$, where $B_0$ is the size of a baseline WAV summary in which only edge patterns are used and no multiset-form statistics are used. Figure~\ref{fig:exp-budget} shows the results on DBLP and Youtube as $\alpha$ is varied from 0.01 to 1.

(1) Increasing $B$ generally lowers Median-QE and GMQE because \textsc{WavSC} can store more path statistics and multiset-form statistics which are essential for increasing accuracy. However, the gain in accuracy gradually levels off on both datasets because more redundant statistics are added to the summary as $B$ increases, which do not help improve the accuracy.

(2) The online latency increases with $B$ because the estimation requires access to more path statistics and multiset-form statistics.

\begin{figure}[t]
    \centering
    \includegraphics[width=\linewidth]{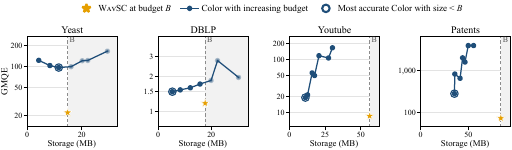}
    \caption{Comparison between \textsc{WavSC} and \textsc{Color} under the same storage budget.}
    \label{fig:exp-equal-storage}
\end{figure}

\noindent\underline{\textbf{Comparison under the Same Storage Budget.}}
Figure~\ref{fig:exp-equal-storage} shows the GMQE of \textsc{WavSC} and \textsc{Color} under the same storage budget $B$. Since \textsc{PathCE} cannot finish on most datasets, and the index size of \textsc{FaSTest-indexed} far exceeds $B$, we mainly compare \textsc{WavSC} with \textsc{Color} whose summary size is adjusted by varying the number of colors from 32 to 128. On Yeast, DBLP, Youtube, and Patents, \textsc{WavSC} is more accurate than the most accurate \textsc{Color} with summary size less than $B$. On IMDB, the size of the \textsc{Color} summary hardly changes as the number of colors grows. Both \textsc{Color} and \textsc{PathCE} fit in the storage size $B$ but are less accurate than \textsc{WavSC}. The results about Median-QE and P90-QE are given in Appendix~\ref{apx:equal-storage}.

\begin{figure}[t]
    \centering
    \includegraphics[width=\linewidth]{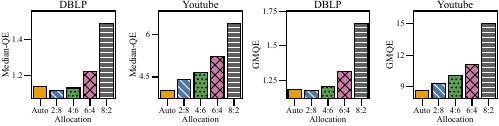}
    \caption{Effects of storage allocation.}
    \label{fig:exp-budget-alloc}
\end{figure}

\noindent\underline{\textbf{Effects of Storage Allocation.}}
Given a fixed space in the WAV summary to store path statistics and multiset-form statistics, we study how the allocation of this space affects the accuracy of \textsc{WavSC}. We compared the allocation automatically determined by our integer program with four fixed allocations 2:8, 4:6, 6:4, and 8:2. A fixed allocation $a$:$b$ represents the ratio of the space assigned to path statistics and multiset-form statistics. Figure~\ref{fig:exp-budget-alloc} shows the accuracy of \textsc{WavSC} when different allocations are used. (1) The allocation automatically determined by our integer program stays close to the best fixed allocation without dataset-specific tuning. (2) The 8:2 allocation indicates that over-allocation for path statistics usually decreases the accuracy.

\begin{figure}[t]
    \centering
    \includegraphics[width=\linewidth]{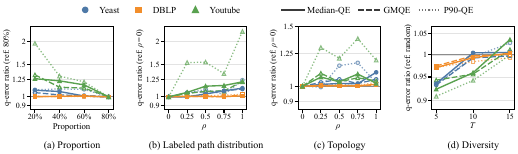}
    \caption{Effects of query workloads.}
    \label{fig:exp-workload}
\end{figure}

\noindent\underline{\textbf{Effects of Query Workloads.}}
Figure~\ref{fig:exp-workload} shows how a query workload affects the accuracy of \textsc{WavSC}. In this figure, the evaluation metric for a query is the ratio of the q-error to that obtained in a reference setting, so a ratio below 1 means improvement over the reference setting. 

\textit{\underline{(1) Varying the proportion of queries for summary construction.}} Figure~\ref{fig:exp-workload}(a) shows the effects of the proportion of queries for summary construction. We fix the test queries and build the summary with 20\% to 80\% of queries in the workload. The reference setting uses 80\% of queries for summary construction. The figure shows that fewer queries for summary construction tend to increase q-errors, most clearly on Youtube, while q-errors change slightly on DBLP.

\textit{\underline{(2) Workload shift.}} Figures~\ref{fig:exp-workload}(b) and~\ref{fig:exp-workload}(c) show the effects of workload shift, including labeled path distribution shift and topology shift. Following GOOD~\cite{GOOD:DBLP:conf/nips/GuiLWJ22}, we split the workload into two equal-sized groups $X$ and $Y$, either by labeled path distribution\footnote{A query is represented by the vector of frequencies of its labeled paths of lengths 1 and 2.} or by average vertex degree which captures query topology. Half queries in group $X$ are used as test queries. The other half of queries in $X$ are used for summary construction, and a fraction $\rho$ of them are replaced by queries in group $Y$. The reference setting uses $\rho = 0$. As $\rho$ increases, the GMQE increases by at most 21\% under labeled path distribution shift and at most 9\% under topology shift, while the P90-QE is more sensitive on Youtube. The errors of the query-independent baselines do not change with $\rho$. For all $\rho$, \textsc{WavSC} is more accurate than \textsc{Color} on all three datasets and than \textsc{PathCE} on Yeast, the only dataset where \textsc{PathCE} finishes. \textsc{FaSTest} is more accurate than \textsc{WavSC} for all $\rho$ (see Appendix~\ref{apx:workload-shift}).

\textit{\underline{(3) Varying workload diversity}.} Figure~\ref{fig:exp-workload}(d) shows the effects of workload diversity. Following \textsc{Sankofa}~\cite{Sankofa:DBLP:journals/pvldb/BainsonMZMK26}, we cluster the queries in the workload into 15 clusters according to their labeled path distributions. To control workload diversity, for $T = 5, 10, 15$, half queries in $T$ clusters are selected as test queries, and a fixed number of queries are randomly selected from the other half for summary construction. The reference setting selects the same number of queries for summary construction from all clusters randomly. When $T = 5$, the q-errors are lower than those obtained in the reference setting because the test queries are more similar to the queries selected from the five clusters for summary construction than to those selected in the reference setting. The differences between errors are insignificant when $T = 15$ because the selected queries for summary construction cover all clusters.

\section{Conclusion}
\label{sec:conclusion}

WAV is the first workload-dependent storage-budgeted summary. \textsc{WavSC} can fast and accurately estimate the cardinality of a query only based on the WAV summary without accessing the data graph. \textsc{WavSC} is the most accurate summary-based method, and it is more accurate and faster than the state-of-the-art summary-and-learning-based method on most datasets. \textsc{WavSC} strikes a balance among accuracy, efficiency, and summary size. Future work includes maintaining the WAV summary when the data graph and workload change.

\section*{Acknowledgments}
This work was supported by the National Natural Science Foundation of China (No.~62472123).

\clearpage



\appendix

\section{Instantiations of the Framework}
\label{apx:instantiations}

We present how the formal framework of summary for ASC formulated in Definition~\ref{def:formal-summary} is instantiated to reformulate the summaries in Table~\ref{tab:existing-summaries}. Note that \textsc{C-Set} and \textsc{SumRDF} are designed for RDF graphs, where each edge is labeled with a predicate $p$. For these two summaries, we use $p$ to denote the pattern consisting of a single edge labeled with $p$, and the endpoints of the edge are the pivot vertices of the pattern.

\begin{example}\label{eg:LG-reformulation}
    The lifted graph (LG) summary in \textsc{Color}~\cite{COLOR:DBLP:journals/pvldb/DeedsSKS24} can be reformulated as $(\mathcal{V}_{\text{LG}}, \mathcal{P}_{\text{LG}}, \mathcal{E}_{\text{LG}}, \break \mathcal{M}_{\text{LG}})$. Let $C$ be a set of colors, and let $\pi: V_G \to C$ be a quasi-stable coloring of the vertices of $G$.
    \begin{align*}
        \mathcal{V}_{\text{LG}} &:= \{V_c = \{v \in V_G \mid \pi(v) = c\} \mid c \in C\},\\
        \mathcal{P}_{\text{LG}} &:= \{(c, c') \mid (v, v') \in E_G, \pi(v) = c, \pi(v') = c'\},\\
        \mathcal{E}_{\text{LG}} &:= \{(V_c, V_{c'}, (c, c')) \mid (c, c') \in \mathcal{P}_{\text{LG}}\},\\
        \mathcal{M}_{\text{LG}} &:= \{\tau\},
    \end{align*}
    where $\tau$ maps each $(V_c, V_{c'}, (c, c')) \in \mathcal{E}_{\text{LG}}$ to one of the statistics (minimum out-degree, maximum out-degree, or average out-degree) about $M((c, c') \mid V_c, V_{c'})$ (i.e., $E_{cc'}$) proposed in \textsc{Color}~\cite{COLOR:DBLP:journals/pvldb/DeedsSKS24}.
\end{example}

\begin{example}\label{eg:PSG-reformulation}
    The path-centric summary graph (PSG) summary in \textsc{PathCE}~\cite{PathCE:DBLP:journals/pvldb/WangYL25} can be reformulated as $(\mathcal{V}_{\text{PSG}}, \mathcal{P}_{\text{PSG}}, \mathcal{E}_{\text{PSG}}, \mathcal{M}_{\text{PSG}})$. For each label $l \in L_G$, let $l^1, l^2, \dots, l^M$ be the subdivided labels of $l$. Assume that the labeling function $l_G$ assigns the sub-labels to the vertices in $G$.
    \begin{align*}
        \mathcal{V}_{\text{PSG}} &:= \{V_{l^i} = \{v \in V_G \mid l_G(v) = l^i\} \mid l \in L_G, i = 1, 2, \dots, M\},\\
        \mathcal{P}_{\text{PSG}} &:= \{(l_G(v_1), l_G(v_2), \dots, l_G(v_p)) \mid (v_1, v_2, \dots, v_p) \text{ is a path in } G\},\\
        \mathcal{E}_{\text{PSG}} &:= \{(V_s, V_t, P) \mid P = (l_1^{i_1}, l_2^{i_2}, \dots, l_p^{i_p}) \in \mathcal{P}_{\text{PSG}}, s = l_1^{i_1}, t = l_p^{i_p}\},\\
        \mathcal{M}_{\text{PSG}} &:= \{\tau_1, \tau_2, \tau_3\},
    \end{align*}
    where $\tau_1$, $\tau_2$, and $\tau_3$ map each $(V_s, V_t, P) \in \mathcal{E}_{\text{PSG}}$ to the three statistics about $M(P \mid V_s, V_t)$ proposed in \textsc{PathCE}~\cite{PathCE:DBLP:journals/pvldb/WangYL25}.
\end{example}

\begin{example}\label{eg:CS-reformulation}
    The query-dependent candidate space (CS) summary in \textsc{FaSTest}~\cite{FaSTest:DBLP:journals/pvldb/ShinSPH24} and \textsc{FlowSC}~\cite{FLOWSC:DBLP:journals/pvldb/GuoYZWZL25} can be reformulated as $(\mathcal{V}_{\text{CS}}, \mathcal{P}_{\text{CS}}, \mathcal{E}_{\text{CS}}, \mathcal{M}_{\text{CS}})$.
    \begin{align*}
        \mathcal{V}_{\text{CS}} &:= \{C(u) \mid u \in V_Q\},\\
        \mathcal{P}_{\text{CS}} &:= \{(l, l') \mid (u, u') \in E_Q, l = l_Q(u), l' = l_Q(u')\},\\
        \mathcal{E}_{\text{CS}} &:= \{(C(u), C(u'), (l, l')) \mid (u, u') \in E_Q, l = l_Q(u), l' = l_Q(u')\},\\
        \mathcal{M}_{\text{CS}} &:= \{\tau\},
    \end{align*}
    where $\tau$ maps each $(C(u), C(u'), (l, l')) \in \mathcal{E}_{\text{CS}}$ to $M((l, l') \mid C(u), C(u'))$.
\end{example}

\begin{example}\label{eg:CSet-reformulation}
    The characteristic sets summary in \textsc{C-Set}~\cite{C-Set:DBLP:conf/icde/NeumannM11} can be reformulated as $(\mathcal{V}_{\text{CSet}}, \mathcal{P}_{\text{CSet}}, \break \mathcal{E}_{\text{CSet}}, \mathcal{M}_{\text{CSet}})$. For each $v \in V_G$, the characteristic set of $v$ is
    \begin{equation*}
        S(v) := \{p \mid v \text{ has an outgoing edge labeled with } p\}.
    \end{equation*}
    Let $\mathcal{S} = \{S(v) \mid v \in V_G, S(v) \neq \emptyset\}$.
    \begin{align*}
        \mathcal{V}_{\text{CSet}} &:= \{V_S = \{v \in V_G \mid S(v) = S\} \mid S \in \mathcal{S}\} \cup \{V_G\},\\
        \mathcal{P}_{\text{CSet}} &:= \{p \mid p \text{ is a predicate in } G\},\\
        \mathcal{E}_{\text{CSet}} &:= \{(V_S, V_G, p) \mid S \in \mathcal{S}, p \in S\},\\
        \mathcal{M}_{\text{CSet}} &:= \{\tau_1, \tau_2\}.
    \end{align*}
    Let $M(p \mid V_S, V_G)$ be the set of the edges labeled with $p$ starting from the vertices in $V_S$. For all $(V_S, V_G, p) \in \mathcal{E}_{\text{CSet}}$, $\tau_1$ maps $(V_S, V_G, p)$ to the number of distinct source vertices in $M(p \mid V_S, V_G)$, that is, $\tau_1(V_S, V_G, p) = |V_S|$, and $\tau_2$ maps $(V_S, V_G, p)$ to $|M(p \mid V_S, V_G)|$, that is, $\tau_2(V_S, V_G, p) = |M(p \mid V_S, V_G)|$.
\end{example}

\begin{example}\label{eg:SumRDF-reformulation}
    The summarization summary in \textsc{SumRDF}~\cite{SumRDF:DBLP:conf/www/StefanoniMK18} can be reformulated as $(\mathcal{V}_{\text{SumRDF}}, \break \mathcal{P}_{\text{SumRDF}}, \mathcal{E}_{\text{SumRDF}}, \mathcal{M}_{\text{SumRDF}})$. Let $\mu$ map each $v \in V_G$ to a bucket, where \textsc{SumRDF} puts the vertices with the same label and similar connections into the same bucket.
    \begin{align*}
        \mathcal{V}_{\text{SumRDF}} &:= \{V_b = \{v \in V_G \mid \mu(v) = b\} \mid b \text{ is a bucket}\},\\
        \mathcal{P}_{\text{SumRDF}} &:= \{p \mid p \text{ is a predicate in } G\},\\
        \mathcal{E}_{\text{SumRDF}} &:= \{(V_b, V_{b'}, p) \mid M(p \mid V_b, V_{b'}) \neq \emptyset\},\\
        \mathcal{M}_{\text{SumRDF}} &:= \{\tau\},
    \end{align*}
    where $\tau$ maps each $(V_b, V_{b'}, p) \in \mathcal{E}_{\text{SumRDF}}$ to $|M(p \mid V_b, V_{b'})|$ which is called the weight of the summary edge $(V_b, V_{b'}, p)$ in \textsc{SumRDF}.
\end{example}

\begin{example}\label{eg:FactorJoin-reformulation}
    The summary in \textsc{FactorJoin}~\cite{FactorJoin:DBLP:journals/pacmmod/WuNAKM23} can be reformulated as $(\mathcal{V}_{\text{FJ}}, \mathcal{P}_{\text{FJ}}, \mathcal{E}_{\text{FJ}}, \mathcal{M}_{\text{FJ}})$ by viewing the edges with endpoint labels $l$ and $l'$ as a table whose join keys are the source and target vertices. For each label $l$, \textsc{FactorJoin} partitions the vertices with label $l$ into bins. Let $\mathcal{B}$ be the set of all bins.
    \begin{align*}
        \mathcal{V}_{\text{FJ}} &:= \mathcal{B} \cup \{V_G\},\\
        \mathcal{P}_{\text{FJ}} &:= \{(l_G(v), l_G(v')) \mid (v, v') \in E_G\},\\
        \mathcal{E}_{\text{FJ}} &:= \{(B, B', P), (B, V_G, P), (V_G, B', P) \mid B, B' \in \mathcal{B}, P \in \mathcal{P}_{\text{FJ}}, M(P \mid B, B') \neq \emptyset\},\\
        \mathcal{M}_{\text{FJ}} &:= \{\tau_1, \tau_2\},
    \end{align*}
    where $\tau_1$ maps each $(B, B', P) \in \mathcal{E}_{\text{FJ}}$ to $|M(P \mid B, B')|$, $\tau_2$ maps each $(B, V_G, P) \in \mathcal{E}_{\text{FJ}}$ to $\max_{v \in B} |M(P \mid \{v\}, V_G)|$, and $\tau_2$ maps each $(V_G, B', P) \in \mathcal{E}_{\text{FJ}}$ to $\max_{v' \in B'} |M(P \mid V_G, \{v'\})|$. \textsc{FactorJoin} trains a machine learning model for each $P$ to approximate $\tau_1$, and $\tau_2$ is the frequency of the most frequent value in each bin.
\end{example}

\begin{example}\label{eg:Alley-reformulation}
    The tangled pattern index (TP-index) in \textsc{Alley}~\cite{Alley:DBLP:conf/sigmod/KimKFH21} can be reformulated as $(\mathcal{V}_{\text{TPI}}, \mathcal{P}_{\text{TPI}}, \mathcal{E}_{\text{TPI}}, \mathcal{M}_{\text{TPI}})$. Let $\mathcal{Q}$ be the set of tangled patterns in the TP-index, i.e., the small patterns for which the sampling of \textsc{Alley} fails frequently. For $q \in \mathcal{Q}$ and $u \in V_q$, let $(q, u, u)$ denote the pattern $q$ whose two pivot vertices are both $u$.
    \begin{align*}
        \mathcal{V}_{\text{TPI}} &:= \{V_G\},\\
        \mathcal{P}_{\text{TPI}} &:= \{(q, u, u) \mid q \in \mathcal{Q}, u \in V_q\},\\
        \mathcal{E}_{\text{TPI}} &:= \{(V_G, V_G, P) \mid P \in \mathcal{P}_{\text{TPI}}\},\\
        \mathcal{M}_{\text{TPI}} &:= \{\tau\},
    \end{align*}
    where $\tau$ maps each $(V_G, V_G, (q, u, u))$ to the set of the vertices that $u$ is mapped to in the matches in $M((q, u, u) \mid V_G, V_G)$, that is, the domain of $u$ in $q$ materialized by \textsc{Alley}.
\end{example}

\begin{example}\label{eg:CEG-reformulation}
    The Markov table used by CEG~\cite{CEG:DBLP:journals/pvldb/ChenHWSS22} can be reformulated as $(\mathcal{V}_{\text{MT}}, \mathcal{P}_{\text{MT}}, \mathcal{E}_{\text{MT}}, \mathcal{M}_{\text{MT}})$. Let $h$ be the maximum number of edges in the patterns in the Markov table. Because $\mathcal{V}_{\text{MT}}$ contains only $V_G$, the two pivot vertices of each pattern can be chosen arbitrarily.
    \begin{align*}
        \mathcal{V}_{\text{MT}} &:= \{V_G\},\\
        \mathcal{P}_{\text{MT}} &:= \{P \mid P \text{ is a connected pattern with at most } h \text{ edges}\},\\
        \mathcal{E}_{\text{MT}} &:= \{(V_G, V_G, P) \mid P \in \mathcal{P}_{\text{MT}}\},\\
        \mathcal{M}_{\text{MT}} &:= \{\tau\},
    \end{align*}
    where $\tau$ maps each $(V_G, V_G, P) \in \mathcal{E}_{\text{MT}}$ to $|M(P \mid V_G, V_G)|$, i.e., $\operatorname{card}(P, G)$.
\end{example}

\section{Proof of Theorem~\ref{thm:residual-budget}}
\label{apx:relaxed-allocation}

\begin{proof}
Recall that the summary configuration problem maximizes the total benefit under the storage budget $B$. Therefore,
\begin{equation*}
    O^* = \max_{\substack{x_t \in \{0, 1\}, \forall t \in \mathcal{T}\\y_P \in \{0, 1\}, \forall P \in \mathcal{P}}} \left\{\sum_{t \in \mathcal{T}} b(t) x_t + \sum_{P \in \mathcal{P}} b(P) y_P \,\middle|\, \sum_{t \in \mathcal{T}} c_t x_t + \sum_{P \in \mathcal{P}} c_P y_P \le B\right\}.
\end{equation*}
Let the optimal solution be $x_t^*$ for all $t \in \mathcal{T}$ and $y_P^*$ for all $P \in \mathcal{P}$. The total storage cost for the optimal solution is
\begin{equation*}
    C^* = \sum_{t \in \mathcal{T}} c_t x_t^* + \sum_{P \in \mathcal{P}} c_P y_P^* \le B.
\end{equation*}

For a certain threshold $\lambda \ge 0$, the value of the objective function is given by
\begin{equation*}
    O_\lambda = \sum_{t \in \mathcal{T}} b(t) x_t(\lambda) + \sum_{P \in \mathcal{P}} b(P) y_P(\lambda),
\end{equation*}
and the total storage cost is given by
\begin{equation*}
    C_\lambda = \sum_{t \in \mathcal{T}} c_t x_t(\lambda) + \sum_{P \in \mathcal{P}} c_P y_P(\lambda).
\end{equation*}
By the assumption in Theorem~\ref{thm:residual-budget}, we have $C_\lambda\le B$.

Consider the Lagrangian objective
\begin{equation*}
    \mathcal{L}_\lambda(x, y) = \sum_{t \in \mathcal{T}} (b(t) - \lambda c_t) x_t + \sum_{P \in \mathcal{P}} (b(P) - \lambda c_P) y_P.
\end{equation*}
By the definitions of $x_t(\lambda)$ and $y_P(\lambda)$, the threshold solution, that is, $x_t(\lambda)$ for all $t \in \mathcal{T}$ and $y_P(\lambda)$ for all $P \in \mathcal{P}$, maximizes $\mathcal{L}_\lambda(x, y)$. In other words, it selects every object with a positive coefficient $b(t) - \lambda c_t$ or $b(P) - \lambda c_P$ and excludes every object with a negative coefficient $b(t) - \lambda c_t$ or $b(P) - \lambda c_P$; an object with a zero coefficient $b(t) - \lambda c_t$ or $b(P) - \lambda c_P$ may be either selected or excluded without changing the objective. Therefore,
\begin{equation*}
    O^* - \lambda C^* \le O_\lambda - \lambda C_\lambda.
\end{equation*}
Since $\lambda \ge 0$ and $C^* \le B$, it follows that
\begin{equation*}
    O^* \le O_\lambda + \lambda(C^* - C_\lambda) \le O_\lambda + \lambda (B - C_\lambda).
\end{equation*}

Because the threshold solution is feasible, its objective value cannot exceed the optimum $O^*$, that is, $O_\lambda \le O^*$. Combining this inequality with the preceding upper bound gives
\begin{equation*}
    0 \le O^* - O_\lambda \le \lambda (B - C_\lambda).
\end{equation*}
Substituting the definitions of $O_\lambda$ and $C_\lambda$ yields exactly the inequality in Theorem~\ref{thm:residual-budget}.
\end{proof}

\section{Complexity Analysis}
\label{apx:complexity}

We analyze the time complexity of constructing the WAV summary (Section~\ref{sec:summary-construction}) and the \textsc{WavSC} estimator (Section~\ref{sec:wavsc-estimator}).

\subsection{Complexity of Summary Construction}
\label{apx:complexity-construction}

The WAV summary is constructed in four consecutive steps C1--C4. We analyze the time complexity of each step.

\noindent\textbf{\underline{Notation.}} Let $\|W\| = \sum_{Q \in W} |E_Q|$ be the total number of query edges, and let $\Pi_W$ be the multiset of the paths of lengths 2 to $\ell_{\max}$ in the queries of $W$. Let $N = |\mathcal{T}| + |\mathcal{P}|$ be the number of variables in the integer program in Eq.~\eqref{eqn:wav-budget-objective}. Because $\mathcal{T}$ contains $(u, V_j, P)$ for every vertex $u \in V_i$ even if $R(u, V_j, P) = \emptyset$, we have $|\mathcal{T}| \le K|L|^2|V_G|$. Let $n_s$ be the total number of edges in the paths sampled for estimating the closure probabilities in Step~C4. We assume that $G$ has no isolated vertices, so $|V_G| = O(|E_G|)$. We assume that each insertion or lookup in a hash table takes constant time. Table~\ref{tab:complexity-steps} summarizes the time complexity of Steps C1--C4.

\begin{table}[t]
    \centering
    \caption{Time complexity of the summary construction steps.}
    \label{tab:complexity-steps}
    \begin{tabular}{@{}ll@{}}
        \toprule
        Step & Time complexity \\
        \midrule
        C1: Vertex grouping & $O(K|E_G| + K^2(|V_G| + \|W\|))$ \\
        C2: Candidate extraction & $O(|E_G| + \|W\| + \ell_{\max}|\Pi_W|)$ \\
        C3: Calculating statistics & $O(|E_G| + \sum_{P \in \mathcal{P}} \operatorname{card}(P, G))$ \\
        C3: Formulating the integer program & $O(|\mathcal{T}| + K^3|\mathcal{P}|)$ \\
        C3: Solving the integer program & $O(N \log N)$ \\
        C4: Output of statistics & $O(|E_G| + |\mathcal{T}| + K^2|\mathcal{P}|)$ \\
        C4: Estimating closure probabilities & $O(n_s)$ \\
        \bottomrule
    \end{tabular}
\end{table}

\noindent\textbf{\underline{Complexity of Step~C1.}} Step~C1 consists of an initialization and at most $K$ iterations because each iteration either increases $|\mathcal{V}|$ by one or ends the procedure.

\textit{(1) Initialization.} A hash table maps each label pair $(a, b)$ to the number of query edges whose endpoints have labels $a$ and $b$. Building the hash table takes $O(\|W\|)$ time. The initial partition is obtained by the degree-based partitioning with at most $K$ splits. Each split selects the group with the largest degree dispersion and divides it by the mean total degree, which takes $O(|V_G|)$ time. Hence, the initialization takes $O(\|W\| + K|V_G|)$ time.

\textit{(2) Iterations.} Apart from the values of $\operatorname{freq}(\cdot, \cdot)$, each iteration works as follows. The values $d(v, V_j)$ for all $v \in V_G$ and $V_j \in \mathcal{V}$ are kept in a $|V_G| \times K$ array. One scan of $E_G$ fills the array in $O(|E_G| + K|V_G|)$ time. One scan of the array gives the maximum and the minimum of $d(v, V_j)$ over $v \in V_i$ for all pairs $(V_i, V_j)$ in $O(K|V_G|)$ time. Selecting the pair $(V_i, V_j)$ with the highest score and dividing $V_i$ take $O(K^2 + |V_G|)$ time, which is $O(K|V_G|)$ because $K \le |V_G|$. Thus, each iteration takes $O(|E_G| + K|V_G|)$ time, so executing at most $K$ iterations take $O(K|E_G| + K^2|V_G|)$ time.

\textit{(3) Evaluating $\operatorname{freq}(\cdot, \cdot)$}. Most values of $\operatorname{freq}(\cdot, \cdot)$ in Eq.~\eqref{eqn:score-function} do not change between iterations, so we count them over all iterations. With a hash set for the label set $\Lambda(V_i)$ of each group, each value is calculated in $O(\|W\|)$ time by scanning the hash table of label pairs. A division of $V_i$ only changes the values for the $O(K)$ pairs involving $V^1_i$ or $V^2_i$. Hence, the values are calculated for $O(K^2)$ pairs over all iterations, which takes $O(K^2\|W\|)$ time.

Finally, summing the three parts, Step~C1 takes $O(K|E_G| + K^2(|V_G| + \|W\|))$ time.

\noindent\textbf{\underline{Complexity of Step~C2.}} Step~C2 collects the candidates and calculates their frequencies.

\textit{(1) Candidate collection.} One scan of $E_G$ collects the candidate edge patterns in $O(|E_G|)$ time. The candidate multi-hop path patterns are collected by enumerating $\Pi_W$, and each path is mapped to its label sequence in $O(\ell_{\max})$ time. Hence, the candidates are collected in $O(|E_G| + \ell_{\max}|\Pi_W|)$ time.

\textit{(2) Frequency calculation.} One scan of the query edges and $\Pi_W$ fills a hash table that maps each label sequence to the number of queries containing it, which takes $O(\|W\| + |\Pi_W|)$ time. This table gives $f(P, W)$ for all candidates.

Finally, summing the two parts, Step~C2 takes $O(|E_G| + \|W\| + \ell_{\max}|\Pi_W|)$ time.

\noindent\textbf{\underline{Complexity of Step~C3.}} Step~C3 consists of three parts: calculating the statistics of candidates, formulating the integer program, and approximately solving the integer program. The benefits depend on the statistics, so the statistics are calculated first.

\textit{(1) Calculating the statistics of candidates.} Step~C3 keeps the counts of each vertex in a hash table keyed by $(u, V_j, P)$ and the group-level values in a hash table keyed by $(V_i, V_j, P)$. For edge patterns, one scan of the adjacency lists gives all nonzero $|R(u, V_j, P)|$ in $O(|E_G|)$ time. This scan only visits the vertices $u$ with $R(u, V_j, P) \ne \emptyset$. Each of the other vertices in $V_i$ contributes $\tau_{\mathrm{open}}(V_i, V_j, P)^2$ to $\sum_{u \in V_i} \Delta_{\mathrm{group}}(u, V_j, P)$, so this sum and $\tau_{\mathrm{open}}(V_i, V_j, P)$ follow in the same time. For multi-hop path patterns, the statistics of all candidates can be calculated in one pass of enumeration. A hash table maps each pair of a vertex $v$ and a label $a$ to the out-neighbors of $v$ with label $a$, and a hash set stores $E_G$. Both are built in $O(|E_G|)$ time. Starting from every vertex, the pass extends paths edge by edge. Each extension only visits the out-neighbors with the labels that follow the current prefix in some candidate, so the pass only visits the matches of the prefixes of candidates. For each complete match from $u$ to $v$, it increases the count of $(u, V_j, P)$ with $v \in V_j$ by one. It also checks whether $(v, u) \in E_G$ in the hash set of $E_G$. These counts give $\tau_{\mathrm{open}}$, $\tau_{\mathrm{close}}$, and $\Delta_{\mathrm{group}}$ for the multi-hop path patterns. The $n$ sampled paths in Eq.~\eqref{eqn:closure-uncertainty} can be drawn by reservoir sampling in the same pass. Every prefix of a candidate is either a candidate or a single edge, so the pass visits $O(|E_G| + \sum_{P \in \mathcal{P}} \operatorname{card}(P, G))$ paths. Therefore, calculating the statistics takes $O(|E_G| + \sum_{P \in \mathcal{P}} \operatorname{card}(P, G))$ time.

\textit{(2) Formulating the integer program.} Formulating the integer program requires calculating all benefits and costs. With the statistics calculated earlier, calculating $b(t)$ and $c_t$ takes $O(1)$ time for each $t \in \mathcal{T}$ because all $u \in V_i$ share the denominator of $\tilde\Delta_{\mathrm{group}}(u, V_j, P)$. For each $P \in \mathcal{P}$, Eq.~\eqref{eqn:independent-path-composition} sums over $K$ groups for each of the $K^2$ pairs $(V_i, V_k)$, so calculating $\Delta_{\mathrm{chain}}$ takes $O(K^3)$ time. Calculating the other terms of $b(P)$ and the cost $c_P$ take $O(K^2 \log K)$ time, including the selection of the top-$\lceil \sqrt{|\mathcal{T}_P|} \rceil$ triples. Therefore, calculating the benefits and costs take $O(|\mathcal{T}| + K^3|\mathcal{P}|)$ time.

\textit{(3) Approximately solving the integer program.} Sorting the $N$ optional objects by benefit-cost ratio takes $O(N \log N)$ time, and the longest prefix within $B$ is found in $O(N)$ time.

Finally, since $|\mathcal{T}| \le N$, summing the three parts, Step~C3 takes $O(|E_G| + \sum_{P \in \mathcal{P}} \operatorname{card}(P, G) + K^3|\mathcal{P}| + N \log N)$ time. For a fixed number $K$ of vertex groups, the term $K^3|\mathcal{P}|$ is $O(N)$, so it is absorbed into $N \log N$, yielding $O(|E_G| + \sum_{P \in \mathcal{P}} \operatorname{card}(P, G) + N \log N)$.

\noindent\textbf{\underline{Complexity of Step~C4.}} Step~C4 writes the statistics and calculates the closure probabilities.

\textit{(1) Output of statistics.} Step~C4 writes the selected multisets $R(u, V_j, P)$ and the values $\tau_{\mathrm{open}}$ and $\tau_{\mathrm{close}}$ of the selected multi-hop path patterns. For each triple $(V_i, V_j, P)$ with an edge pattern $P$, it also writes $\tau_{\mathrm{open}}(\overline{V'_i}, V_j, P)$ for the vertices whose multisets are not selected. All these values have already been obtained in Step~C3, so writing them takes $O(|E_G| + |\mathcal{T}| + K^2|\mathcal{P}|)$ time.

\textit{(2) Estimating closure probabilities.} Step~C4 calculates the closure probabilities used in Cases~2 and~3 of Section~\ref{subsec:closure-check-operator-execution} and stores them in the summary, so \textsc{WavSC} does not access $G$ during estimation. As in \textsc{Color}~\cite{COLOR:DBLP:journals/pvldb/DeedsSKS24}, it samples paths and checks the closing edge of each sampled path in the hash set of $E_G$, which takes $O(n_s)$ time.

Finally, summing the two parts, Step~C4 takes $O(|E_G| + |\mathcal{T}| + K^2|\mathcal{P}| + n_s)$ time.

\noindent\textbf{\underline{Overall complexity.}} Summing the time complexity of all steps and using $|\mathcal{T}| \le N$, the WAV summary is constructed in $O(K|E_G| + K^2(|V_G| + \|W\|) + \ell_{\max}|\Pi_W| + \sum_{P \in \mathcal{P}} \operatorname{card}(P, G) + K^3|\mathcal{P}| + N \log N + n_s)$ time, which can be simplified as follows. For a fixed number $K$ of vertex groups, $K|E_G| + K^2|V_G|$ is $O(|E_G|)$ because $|V_G| = O(|E_G|)$, and $K^3|\mathcal{P}|$ is $O(N)$. When $G$ is large, the terms $\|W\|$, $\ell_{\max}|\Pi_W|$, and $n_s$ are insignificant because the workload $W$ and the sampled paths for closure probability estimation are much smaller than $G$. Ignoring these insignificant terms, the summary is constructed in $O(|E_G| + \sum_{P \in \mathcal{P}} \operatorname{card}(P, G) + N \log N)$ time.

\noindent\textbf{\underline{Practical execution time.}} Table~\ref{tab:construction-time} breaks down the summary construction time in Figure~\ref{fig:exp-cost-space} by step. Step~C3 takes the largest proportion of the construction time on all datasets, ranging from \qty{48}{\percent} on IMDB to \qty{90}{\percent} on Youtube. Most of the time of Step~C3 is spent on calculating the benefits and determining the optimal summary configuration.

\begin{table}[t]
    \centering
    \caption{Execution time (in second) of every step of summary construction under the default setting. For Step~C3, the Stat.\ column shows the time of calculating the statistics of candidates, and the Sel.\ column shows the time of calculating the benefits and determining the optimal summary configuration.}
    \label{tab:construction-time}
    \begin{tabular}{@{}lrrrrrr@{}}
        \toprule
        Dataset & C1 & C2 & \multicolumn{2}{c}{C3} & C4 & Total \\
        \cmidrule(lr){4-5}
        & & & Stat. & Sel. & & \\
        \midrule
        Yeast & \num{0.03} & \num{0.04} & \num{0.14} & \num{3.81} & \num{2.27} & \num{6.29} \\
        DBLP & \num{3.62} & \num{2.03} & \num{3.87} & \num{92.48} & \num{9.50} & \num{111.50} \\
        Youtube & \num{13.29} & \num{6.94} & \num{49.14} & \num{380.91} & \num{27.42} & \num{477.70} \\
        Patents & \num{77.77} & \num{38.52} & \num{139.59} & \num{308.74} & \num{179.32} & \num{743.94} \\
        IMDB & \num{443.70} & \num{163.50} & \num{100.81} & \num{569.72} & \num{108.82} & \num{1386.54} \\
        \bottomrule
    \end{tabular}
\end{table}

\subsection{Complexity of Online Estimation}
\label{apx:complexity-estimation}

\noindent\textbf{\underline{Notation.}} Let $(o_1, o_2, \dots, o_n)$ be the estimation plan of $Q$. The paths $P_1, P_2, \dots, P_n$ are edge-disjoint, so $n \le |E_Q|$. At most $K^2$ triples $(V_{\mathrm{src}}, V_{\mathrm{tgt}}, P_i) \in \mathcal{E}_{\mathrm{WAV}}$ are related to each $P_i$. Let $|\mathcal{M}_{\mathrm{WAV}}|$ be the number of values in $\mathcal{M}_{\mathrm{WAV}}$, where each distinct vertex in a stored multiset counts as one value. As noted in Section~\ref{subsec:extension-operator-execution}, a distribution $\pi_u^i(\cdot \mid V)$ keeps one value for each vertex of $V$ that appears in $\mathcal{M}_{\mathrm{WAV}}$ and one shared value for the other vertices of $V$, because the summary cannot distinguish them. Thus, the distributions of an active query vertex have $O(K + |\mathcal{M}_{\mathrm{WAV}}|)$ values in total.

\noindent\textbf{\underline{Complexity of extension operators.}} An extension operator $o_i$ only uses the statistics of the triples related to $P_i$. For each triple, $\sum_{v_t \in V_{\mathrm{tgt}}} \phi^i(v_s, v_t, P_i)$ is either $|R(v_s, V_{\mathrm{tgt}}, P_i)|$ or $\tau_{\mathrm{open}}(S, V_{\mathrm{tgt}}, P_i)$. Hence, the vertices with stored multisets are handled by one scan of these multisets. The vertices in $S$ share the same inner sum, so they are handled in $O(1)$ time for each triple by the sum of $\pi_{s(P_i)}^{i - 1}(\cdot \mid V_{\mathrm{src}})$ over $S$. This sum is the sum over $V_{\mathrm{src}}$ minus the values of the vertices with stored multisets. Thus, calculating $\hat{\operatorname{card}}(Q[i], G)$ and the distributions of $s(P_i)$ and $t(P_i)$ take $O(K^2 + |\mathcal{M}_{\mathrm{WAV}}|)$ time. Each of the at most $|V_Q|$ other active query vertices scales its values in $O(K + |\mathcal{M}_{\mathrm{WAV}}|)$ time. Because $|V_Q| \ge 1$, summing the two parts, $o_i$ takes $O(K^2 + |V_Q|(K + |\mathcal{M}_{\mathrm{WAV}}|))$ time in total.

\noindent\textbf{\underline{Complexity of closure check operators.}} A closure check operator multiplies $\phi^i(v_s, v_t, P_i)$ by a factor that does not depend on $v_s$ and $v_t$, so it keeps one factor for each triple. In Cases~1 and~2, the factor is a value stored in the summary or a ratio of two such values. In Case~3, the factor $\widetilde{\alpha}$ is a weighted average over the at most $K$ candidate groups of $x$, so it takes $O(K)$ time for each triple. After the closure check operators that follow $o_i$, the partial query cardinality and the distributions are calculated as for $o_i$. Thus, each closure check operator takes $O(K^3 + |V_Q|(K + |\mathcal{M}_{\mathrm{WAV}}|))$ time.

\noindent\textbf{\underline{Overall complexity.}} The plan has $n \le |E_Q|$ operators, so after the plan is generated, \textsc{WavSC} takes $O(|E_Q|(K^3 + |V_Q|(K + |\mathcal{M}_{\mathrm{WAV}}|)))$ time. This is $O(|E_Q| \cdot |V_Q| \cdot |\mathcal{M}_{\mathrm{WAV}}|)$ for a fixed number $K$ of vertex groups. The plan generation in Section~\ref{subsec:plan-generation} only examines the paths of $Q$, so its time depends only on $Q$. All values used above are stored in the summary, so \textsc{WavSC} does not access $G$.

\section{Additional Experimental Results}

\subsection{Comparison under the Same Storage Budget}
\label{apx:equal-storage}

\begin{figure}[t]
    \centering
    \includegraphics[width=\linewidth]{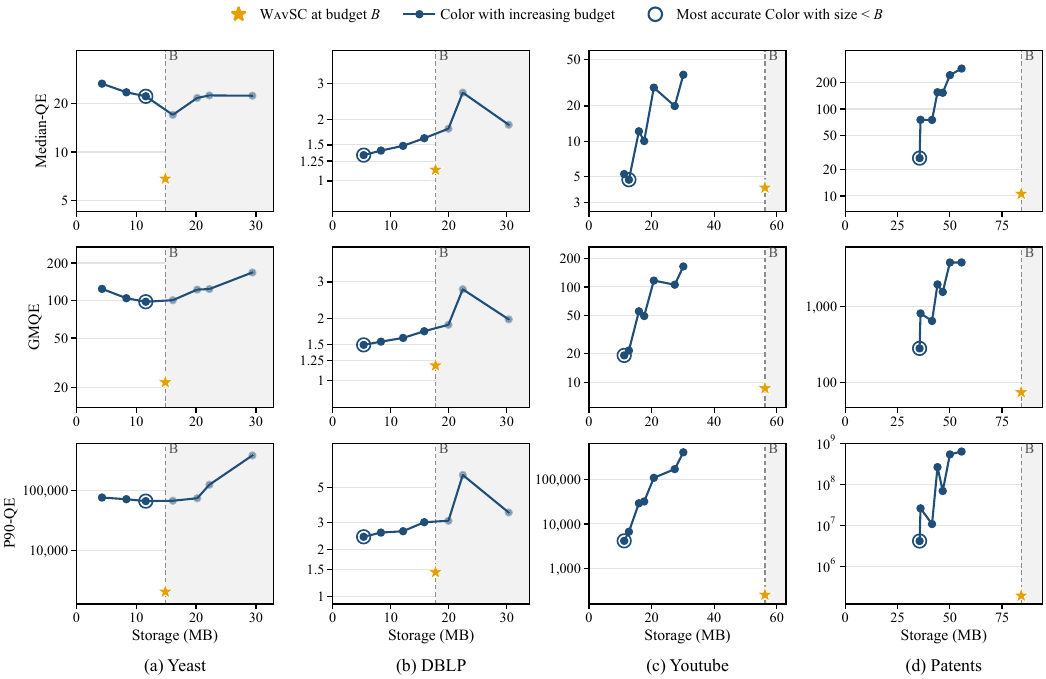}
    \caption{Comparison between \textsc{WavSC} and \textsc{Color} under the same storage budget with more metrics.}
    \label{fig:app-equal-storage}
\end{figure}

In addition to Figure~\ref{fig:exp-equal-storage} in Section~\ref{sec:experiments}, Figure~\ref{fig:app-equal-storage} reports full experimental results, including the Median-QE, GMQE, and P90-QE of \textsc{WavSC} and \textsc{Color} under the same storage budget.

\subsection{Accuracy under Workload Shift}
\label{apx:workload-shift}

Recall that, in Section~\ref{sec:experiments}, Figures~\ref{fig:exp-workload}(b) and~\ref{fig:exp-workload}(c) show the effects of workload shift, including labeled path distribution shift and topology shift, on the accuracy of \textsc{WavSC} using the Median-QE, GMQE, and P90-QE metrics. In addition to these results, Table~\ref{tab:app-workload-shift} reports the Median-QE, GMQE, and P90-QE of all ASC methods tested in our experimental evaluation when the workload shifts. Note that the results in Table~\ref{tab:app-workload-shift} are different from those in Table~\ref{tab:exp-accuracy} as the former is obtained for 25 percent of queries in the workload, but the latter is obtained for 50 percent of queries in the workload.

\begin{table}[t]
    \centering
    \caption{Accuracy under workload shift (lower is better). N/A indicates an unfinished run.}
    \label{tab:app-workload-shift}
    \resizebox{\linewidth}{!}{
        \begin{tabular}{@{}llrrrrrrrrr@{}}
            \toprule
            Dataset & Metric & \textsc{Color} & \textsc{PathCE} & \multicolumn{5}{c}{\textsc{WavSC}} & \textsc{FaSTest} & \textsc{FlowSC} \\
            \cmidrule(lr){5-9}
            & & & & $\rho = 0$ & $\rho = 0.25$ & $\rho = 0.5$ & $\rho = 0.75$ & $\rho = 1$ & & \\
            \midrule
            \multicolumn{11}{@{}c}{\textbf{(a) Labeled path distribution shift}} \\
            \multirow{3}{*}{Yeast} & Median-QE & 28.5 & $3.2\times 10^{6}$ & 6.86 & 6.89 & 7.17 & 7.42 & 7.71 & 1.03 & 31.2 \\
             & GMQE & 114.1 & $1.5 \times 10^{7}$ & 22.1 & 23.2 & 23.9 & 23.9 & 24.6 & 1.07 & 83.8 \\
             & P90-QE & $1.1 \times 10^{5}$ & $3.3 \times 10^{13}$ & $2.9 \times 10^{3}$ & $3.0 \times 10^{3}$ & $3.1 \times 10^{3}$ & $3.1 \times 10^{3}$ & $3.5 \times 10^{3}$ & 1.13 & $1.5 \times 10^{4}$ \\
            \cmidrule(l){1-11}
            \multirow{3}{*}{DBLP} & Median-QE & 1.36 & \multirow{3}{*}{N/A} & 1.13 & 1.13 & 1.13 & 1.13 & 1.14 & 1.01 & 1.51 \\
             & GMQE & 1.51 &  & 1.18 & 1.18 & 1.19 & 1.18 & 1.21 & 1.01 & 1.76 \\
             & P90-QE & 2.56 &  & 1.42 & 1.44 & 1.44 & 1.45 & 1.46 & 1.03 & 3.43 \\
            \cmidrule(l){1-11}
            \multirow{3}{*}{Youtube} & Median-QE & 5.13 & \multirow{3}{*}{N/A} & 3.73 & 3.91 & 4.49 & 4.59 & 4.59 & 1.03 & 4.42 \\
             & GMQE & 23.7 &  & 8.84 & 9.43 & 9.81 & 10.1 & 11.0 & 1.06 & 10.1 \\
             & P90-QE & $7.4 \times 10^{3}$ &  & 241.1 & 515.3 & 453.5 & 427.9 & 583.9 & 1.16 & 248.9 \\
            \midrule
            \multicolumn{11}{@{}c}{\textbf{(b) Topology shift}} \\
            \multirow{3}{*}{Yeast} & Median-QE & 42.8 & $5.2 \times 10^{6}$ & 9.95 & 9.79 & 10.2 & 10.4 & 11.6 & 1.03 & 32.1 \\
             & GMQE & 193.6 & $1.3 \times 10^{7}$ & 31.6 & 31.7 & 33.2 & 32.8 & 33.5 & 1.08 & 75.0 \\
             & P90-QE & $1.8 \times 10^{5}$ & $2.3 \times 10^{14}$ & $4.4 \times 10^{3}$ & $5.0 \times 10^{3}$ & $6.0 \times 10^{3}$ & $6.0 \times 10^{3}$ & $4.4 \times 10^{3}$ & 1.13 & $3.5 \times 10^{4}$ \\
            \cmidrule(l){1-11}
            \multirow{3}{*}{DBLP} & Median-QE & 1.34 & \multirow{3}{*}{N/A} & 1.13 & 1.14 & 1.13 & 1.13 & 1.14 & 1.01 & 1.53 \\
             & GMQE & 1.51 &  & 1.18 & 1.18 & 1.18 & 1.18 & 1.19 & 1.01 & 1.78 \\
             & P90-QE & 2.47 &  & 1.43 & 1.43 & 1.44 & 1.43 & 1.47 & 1.03 & 3.54 \\
            \cmidrule(l){1-11}
            \multirow{3}{*}{Youtube} & Median-QE & 9.69 & \multirow{3}{*}{N/A} & 6.29 & 7.22 & 6.86 & 7.33 & 6.70 & 1.03 & 6.34 \\
             & GMQE & 52.2 &  & 12.9 & 15.6 & 14.5 & 14.0 & 13.0 & 1.06 & 12.3 \\
             & P90-QE & $6.4 \times 10^{4}$ &  & 390.7 & 762.7 & 665.0 & 628.2 & 515.1 & 1.16 & 396.5 \\
            \bottomrule
        \end{tabular}
    }
\end{table}

\end{document}